\documentclass[a4paper,fleqn]{cas-dc}

\usepackage[numbers]{natbib}
\usepackage{float}
\usepackage{rotating}
\usepackage{placeins}
\usepackage{threeparttable}
\usepackage{graphicx}
\usepackage{subcaption}
\usepackage{amsthm}

\usepackage{xcolor}

\def\tsc#1{\csdef{#1}{\textsc{\lowercase{#1}}\xspace}}
\tsc{WGM}
\tsc{QE}
\newdefinition{dfn}{Definition}
\begin{document}\sloppy
\let\WriteBookmarks\relax
\def\floatpagepagefraction{1}
\def\textpagefraction{.001}
\renewcommand{\topfraction}{0.9}
\renewcommand{\bottomfraction}{0.8}
\renewcommand{\textfraction}{0.1}
\renewcommand{\floatpagefraction}{0.8}

% Short title
\shorttitle{}    

% Short author
\shortauthors{}  

% Main title of the paper
\title [mode = title]{Human--LLM Workflows in Knowledge Engineering: Patterns, Design Dimensions and Opportunities}  

% Title footnote mark
% eg: \tnotemark[1]
%\tnotemark[1] 

% Title footnote 1.
% eg: \tnotetext[1]{Title footnote text}
%\tnotetext[1]{} 

% First author
%
% Options: Use if required
% eg: \author[1,3]{Author Name}[type=editor,
%       style=chinese,
%       auid=000,
%       bioid=1,
%       prefix=Sir,
%       orcid=0000-0000-0000-0000,
%       facebook=<facebook id>,
%       twitter=<twitter id>,
%       linkedin=<linkedin id>,
%       gplus=<gplus id>]

  \author[1]{Lise Stork}[orcid=0000-0002-2146-4803]
  \cormark[1]
  \ead{l.stork@uva.nl}
  \ead[url]{https://lisestork.github.io}
  \credit{Conceptualization, Methodology, Writing – original draft, Writing – review \& editing, Visualisation, Data Curation, Validation, Investigation, Software, Formal Analysis}
  \affiliation[1]{organization={Informatics Institute, University of Amsterdam},
              city={Amsterdam},
              country={Netherlands}}

  \author[2]{Yihang Zhao}[orcid=0009-0009-2436-8145]
  \ead{yihang.zhao@kcl.ac.uk}
  \ead[url]{https://yihangzhao.com}
  \credit{Conceptualisation, Methodology, Writing – review \& editing, Validation, Data curation}
  \affiliation[2]{organization={Department of Informatics, King's College London},
              city={London},
              country={United Kingdom}}

  \author[3]{Antonio {De Santis}}[orcid=0009-0006-7579-1080]
  \ead{antonio.desantis@polimi.it}
  \ead[url]{https://www.linkedin.com/in/antonio-dee/}
  \credit{Writing – review \& editing, Validation, Data curation}    
  \affiliation[3]{organization={Politecnico di Milano, Department of Electronics, Information and Bioengineering},
              city={Milan},
              country={Italy}}
              
  \author[7]{David Corsar}[orcid=0000-0001-7059-4594]
  \ead{d.corsar1@rgu.ac.uk}
  \ead[url]{https://rgu-repository.worktribe.com/person/173332/david-corsar}
  \credit{Writing – review \& editing, Validation, Data curation}
  \affiliation[7]{organization={School of Computing, Engineering \& Technology, Robert Gordon University},
              city={Aberdeen},
              country={United Kingdom}}          

  \author[5]{Alexis Ellis}[orcid=0009-0000-8098-4262]
  \ead{ellis.177@wright.edu}
  \ead[url]{https://scholar.google.com/citations?user=T5Vcnk0AAAAJ&hl=en}
  \credit{Writing – review \& editing, Validation, Data curation}
  \affiliation[5]{organization={Department of Computer Science \& Engineering, Wright State University},
              city={Dayton},
              country={United States}}

  \author[4,8]{Arpita Gado}[orcid=0009-0003-0953-9037]
  \ead{a.gado.25@abdn.ac.uk}
  \ead[url]{https://www.abdn.ac.uk/people/a.gado.25}
  \credit{Validation, Data curation}
  \affiliation[4]{organization={Department of Computing Science, University of Aberdeen},
              city={Aberdeen},
              country={United Kingdom}}
  \affiliation[8]{organization={Interdisciplinary Institute,
University of Aberdeen},
              city={Aberdeen},
              country={United Kingdom}}

  \author[1]{Dmitrii Orlov}[orcid=0009-0003-3831-5534]
  \ead{d.s.orlov@uva.nl}
  \ead[url]{https://mitja-o.github.io/}
  \credit{Validation, Data curation}

  \author[5]{Cogan Shimizu}[orcid=0000-0003-4283-8701]
  \ead{cogan.shimizu@wright.edu}
  \ead[url]{kastle.cs.wright.edu/}
  \credit{Writing – review \& editing, Validation, Data curation}

  \author[6]{Nasim {Shirvani-Mahdavi}}[orcid=0009-0006-2733-2242]
  \fnmark[1]
  \ead{nmahdavi@linkedin.com}
  \ead[url]{https://www.linkedin.com/in/nshirvanimahdavi/}
  \credit{Writing – review \& editing, Validation, Data curation}
  \affiliation[6]{organization={LinkedIn},
              city={Mountain View, California},
              country={United States}}

  \author[2]{Elena Simperl}[orcid=0000-0003-1722-947X]
  \ead{elena.simperl@kcl.ac.uk}
  \ead[url]{http://elenasimperl.eu}
  \credit{Conceptualisation, Writing – review \& editing, Validation}

  \author[4,8]{Milan Markovic}[orcid=0000-0002-5477-287X]
  \ead{milan.markovic@abdn.ac.uk}
  \ead[url]{https://www.abdn.ac.uk/people/milan.markovic}
  \credit{Conceptualisation, Writing - original draft, Writing – review \& editing, Validation, Visualisation, Data curation, Investigation, Formal Analysis}

\cortext[1]{Corresponding author}
\fntext[1]{This work was conducted independently of LinkedIn and does not use or disclose any proprietary, confidential, or non-public information from LinkedIn.}

% Here goes the abstract
\begin{abstract}
Knowledge Engineering (KE) requires knowledge engineers and subject matter experts (SMEs) to collaborate effectively to translate human expertise into formal semantic representations, a process that is difficult, time-consuming, and costly. Hybrid workflows that integrate large language models (LLMs) with human expertise aim to combine the complementary strengths of each: seeking to enhance reliability while improving scalability. Fully realising this potential, however, requires a more systematic consideration of how work is decomposed, allocated, and coordinated across human and LLM agents. This paper examines hybrid human-LLM workflows through the lens of crowdsourcing and human--AI interaction research, two fields that have studied these questions extensively. We derive design dimensions and operationalise them as a coding scheme for annotating hybrid KE workflow papers. Our analysis of 25 papers reveals that in current practice, workflows are predominantly sequential pipelines organised around coarse-grained tasks that mirror conventional KE methodology steps. Humans act primarily as operators and reviewers of LLM-generated content rather than as equal collaborators, parallel redundancy, which is a key quality mechanism in crowdsourcing, is largely absent from LLM generation steps, and task decomposition remains underexplored, limiting opportunities for targeted human oversight and quality control. Based on our analysis, we discuss gaps and underexplored design opportunities for hybrid KE workflows.
\end{abstract}

% Use if graphical abstract is present
%\begin{graphicalabstract}
%\includegraphics{}
%\end{graphicalabstract}

% Research highlights
% \begin{highlights}
% \item Human-LLM KE workflows are predominantly sequential macrotask pipelines
% \item In human-LLM KE workflows, humans act as operators and reviewers, rarely as equal collaborators
% \item Parallel redundancy, key in crowdsourcing, is largely absent from human-LLM workflows steps
% \item Task decomposition is underexplored in human-LLM KE workflows, limiting human oversight and quality control
% \item Design dimensions from crowdsourcing and human-AI interaction can inform human-LLM KE workflow design
% \end{highlights}

% Keywords

\maketitle

% Main text
\section{Introduction}\label{sec:intro}
Knowledge engineering (KE) is the discipline of acquiring, representing and integrating human knowledge into machines in the form of \textit{semantic artifacts}, that allow computer systems to solve complex problems requiring domain knowledge~\cite{schreiber2000knowledge,STUDER1998161}. Knowledge engineering is often a collaborative activity, particularly in ontology engineering, where knowledge artifacts are developed and maintained by multiple stakeholders~\cite{simperl2014collaborative}. This is challenging because it involves translating complex, often tacit human expertise into a structured form that computers can use. Specifically, (1) correctly acquiring and encoding expert knowledge requires both knowledge engineers and subject matter experts (SMEs) to collaborate effectively~\cite{mansfield2021capturing}, while overcoming the knowledge acquisition bottleneck---i.e., the difficulty, time, and cost involved in eliciting and formalising expert knowledge~\cite{cullen1988knowledge,buchanan1993readings}, and (2) ensuring encoded knowledge is correct, consistent and reliable is non-trivial~\cite{rector2004owl}, especially when SMEs have little familiarity with formal knowledge representation languages. 

To mitigate these challenges, prior work has explored a range of approaches to structuring the KE process. These include fully automated pipelines based on artificial intelligence (AI) techniques (e.g.,~\cite{lippolis2025ontology}), as well as human-driven workflows such as crowdsourcing (e.g.,~\cite{acosta2018detecting,simperl2013knowledge,hanika2014ucomp,bu2018using}), where groups of individuals collaboratively perform KE tasks. Additionally, workflows that integrate both human and AI capabilities---referred to here as \textit{hybrid} workflows---aim to combine the complementary strengths of each (e.g.,~\cite{paper_21,paper_5}), seeking to enhance reliability while improving scalability. Given the complementary strengths and limitations of human expertise and AI systems, hybrid approaches have the potential to outperform purely human-driven or fully automated workflows~\cite{vaccaro2024combinations,hemmer2025complementarity}, yet the design of such workflows remains underexplored: it is unclear at what granularity different tasks should be decomposed, where oversight adds most value, how much autonomy AI agents should have in certain tasks, how quality should be assured across workflows, and which cognitive functions each (sub)task demands and whether those are better suited to human or AI agents. The emergence of LLMs introduces new opportunities here, due to their natural language capabilities which can facilitate communication between human and AI agents within KE processes~\cite{voet2025knowledge,koutsiana2025knowledge,paper_25}. 

To fully realise this potential, we argue that the field should more systematically consider how such workflows are composed, how tasks are decomposed and allocated across human and AI agents, and how human-AI collaboration is designed. At present, KE workflows that combine LLMs and humans appear to lack the principled design considerations found in crowdsourcing and human-AI interaction research---fields that have studied these questions extensively---such as effective task decomposition, division of labour, and quality control. This work therefore examines hybrid KE processes through the lens of these two fields, with the aim of identifying design dimensions and opportunities for improvement. Our main contributions are as follows: 
\begin{enumerate}
\item For designing hybrid KE workflows, we derive design dimensions and their key insights from two bodies of work---crowdsourcing and human computation, and human-AI interaction. We subsequently operationalise the dimensions into a coding scheme for annotating hybrid KE workflows. 
\item We compile and annotate a corpus of 25 papers (2022--end 2025) describing hybrid human-LLM workflows in knowledge engineering, representing each as a graph-based workflow, validated through pairwise human validation, using the FAIRWorkflows annotator~\cite{stork2026fairworkflows}.
\item We analyse the corpus along four dimensions: workflow design, quality assurance, cognitive labour and control, and incentivation. In doing so, we report recurring structural and interactional patterns. 
\item We characterise current practice in hybrid KE workflows through the design dimensions, and identify opportunities for improvement.
\end{enumerate}

%%%%%%%%%%%%%%%%%%%%%%%%%%%%%%%%%%%%%%%%%%%%%%%%%%%%%%%%%%%%%%%%%
\section{Knowledge Engineering: Collaboration, Scale, and Automation}
\label{sec:bg-ke}

\paragraph{Knowledge Engineering.}
Knowledge Engineering (KE) is the discipline concerned with the acquisition, representation, organisation, validation, and maintenance of knowledge in forms that enable computational systems to reason, infer, and support decision-making~\cite{STUDER1998161,schreiber2000knowledge}. Traditionally rooted in artificial intelligence and expert systems, KE aims to transform human expertise into structured, machine-interpretable representations. In this work, we refer to such representations as \emph{semantic artifacts}, encompassing ontologies \cite{gruber}, knowledge graphs (KGs) \cite{kgs-hogan,kgs-noy}, rule bases \cite{rule-bases}, and conceptual models \cite{guarino2020philosophical}. While early definitions emphasised the construction of expert systems \cite{expert-lenat}, modern KE encompasses a broader range of activities concerned with constructing, using, and maintaining such artifacts.

\begin{dfn}[Semantic artifact]
In this work, a \emph{semantic artifact} is a machine-actionable formalisation of a conceptualisation that supports the representation, sharing, and reuse of knowledge by humans and machines~\cite{corcho2024maturity}. Semantic artifacts include, among others, ontologies and knowledge graphs. 
\end{dfn}

\paragraph{Knowledge Engineering as a Collaborative Practice.}
KE is fundamentally a collaborative discipline. Producing semantic artifacts requires sustained and effective coordination between at least two distinct roles: \textit{subject matter experts}, who bring practical expertise of a domain to be encoded but often lack the skills to formalise it, and \textit{knowledge engineers}, who can formalise knowledge but lack domain expertise~\cite{siorpaes2010human}. This division of expertise makes collaboration inherently complex: participants bring different backgrounds, vocabularies, and cognitive frameworks, and translating domain knowledge into formal representations requires sustained negotiation between them~\cite{STUDER1998161}. This challenge is widely recognised as the knowledge acquisition bottleneck: the difficulty of eliciting, formalising, and maintaining expert knowledge in a structured representation. Because of this bottleneck, the knowledge elicitation is often labor-intensive and time-consuming~\cite{mansfield2021capturing}. 

\paragraph{Organising Collaborative KE Work.}
To manage these collaborative efforts, various knowledge engineering methodologies have been developed. Traditional KE pipelines generally follow a lifecycle from  knowledge acquisition through formalisation, evaluation, and maintenance. Throughout this process, domain knowledge is progressively refined from informal descriptions into formal semantic representations. Methodologies include eXtreme Design (xD)~\cite{blomqvist2016engineering} and Modular Ontology Modeling (MOMo)~\cite{modular}, which advocate an iterative, pattern-based approach to ontology development, emphasising reuse and continuous refinement through ontology design patterns (ODPs), or NeOns~\cite{neon}, which extends traditional ontology engineering by supporting collaborative development, ontology reuse, re-engineering, and evolution across distributed teams. These methodologies are operationalised through structured elicitation sessions between domain experts and knowledge engineers---interviews, workshops, and iterative review---producing artefacts such as competency questions that define the scope and requirements of the semantic artifact and guide subsequent formalisation~\cite{gruninger1995methodology,bezerra2013evaluating}. Even though KE methodologies structure the collaboration, they still depend on sustained engagement from domain experts whose time and availability are limited, making large-scale KE projects costly and slow~\cite{voet2025knowledge,cullen1988knowledge}.

\paragraph{KE as Distributed Work.}
The aforementioned challenges connect KE to a broader tradition of distributed knowledge work. Drawing on human computation~\cite{quinn2011human,siorpaes2010human} and crowdsourcing \cite{kittur2008crowdsourcing}, this tradition studies how complex tasks can be decomposed into well-defined, independent units with clear input and output specifications, and distributed across many contributors---mobilising broader communities rather than depending on  a small team of domain experts---with the explicit goal of reducing costs and improving speed. Rather than relying on sustained expert engagement, knowledge can be contributed incrementally, distributed across workers, and aggregated to produce reliable results~\cite{quinn2011human,simperl2013knowledge,chklovski2005towards}. Human computation and crowdsourcing approaches have been applied to KE tasks~\cite{simperl2013knowledge} including ontology evaluation and quality assurance~\cite{mortensen2013ontology,mortensen2013developing}, Linked Data quality assessment~\cite{acosta2018detecting}, and ontology alignment~\cite{10.1007/978-3-642-35176-1_33}, and entity annotation~\cite{bu2018using}. In this sense, crowdsourcing is not a departure from KE's collaborative tradition but a scaling of it: extending KE beyond small expert teams by decomposing tasks into smaller units that can be distributed across crowds of laypeople or communities of specialists, with quality assured through aggregation rather than individual expertise. In this model, the knowledge engineer's role shifts from directly eliciting and formalising knowledge to designing the workflow: specifying tasks and setting quality criteria.

\begin{dfn}[Workflow] A \emph{workflow} is a directed graph of tasks, and a \emph{hybrid workflow} is a workflow in which tasks are performed by both humans and machines. KE workflows are a specific variant in which tasks aim at the creation of semantic artifacts.\end{dfn}

\paragraph{Large Language Models as Agents in KE Workflows.}
More recently, rather than scaling human contribution, LLMs have emerged as a means of performing cognitive subtasks that traditionally required human expertise~\cite{llm-kg-roadmap,SHIMIZU2025100862,allen_et_al:TGDK.1.1.3}.  
LLMs have shown particular promise for KE tasks: ontology learning~\cite{giglou2024llms4ol}, entity extraction and classification~\cite{freund2025enriching}, assessing semantic relationships between concepts~\cite{aggarwal2026large}, suggesting alignments between ontologies~\cite{amini2024complex}, and formulating competency questions from domain specifications~\cite{paper_26,paper_25}. LLM-based pipelines extend these capabilities through composition. LLMs can be chained sequentially~\cite{wu2022ai}, they can invoke external tools such as search engines and reasoners, and multiple LLM instances can be coordinated in specialised roles, such as planner, critic, or executor, enabling complex tasks to be broken into stages, each handled by an LLM configured for a specific (sub)goal~\cite{abouali_agentic_2025,plaat_agentic_2025}. However, they also exhibit important weaknesses: hallucination of plausible but incorrect facts~\cite{schillerH}, sensitivity to prompt formulation, and bias and unfairness~\cite{dai2024bias}. %The introduction of LLMs as cognitive agents does not merely add a new tool to existing workflows; it fundamentally changes the nature of collaborative KE. With machines capable of generating, evaluating, and refining knowledge structures, the question is no longer only how to organise collaboration between domain experts, laypeople, and knowledge engineers, but how to delegate work across human and LLM agents according to their complementary strengths, how to maintain quality and oversight when LLM agents operate with significant autonomy. 

 Introducing LLMs as cognitive agents in human KE workflows thus reconnects KE to the principles of \textbf{human computation and crowdsourcing}: task decomposition, agent assignment, and quality assurance---this time, however, applied to workflows where both human and machine agents collaborate. How humans and AI agents divide cognitive labour, interact, and maintain shared responsibility for quality is the subject of \textbf{human-AI interaction} research. Designing hybrid KE workflows requires drawing from both fields. In Section~\ref{sec:design}, we review these two bodies of work: crowdsourcing and human computation on the one hand, and human-AI interaction on the other, to identify the design dimensions that structure our empirical analysis in Section~\ref{sec:analysis}.

%%%%%%%%%%%%%%%%%%%%%%%%%%%%%%%%%%%%%%%%%%%%%%%%%%%%%%%%%%%%%%%%%
\section{Design Dimensions for Hybrid Workflows}\label{sec:design}

Since KE is a collaborative knowledge-construction activity, designing human--AI workflows involves more than deciding whether a particular task should be performed by a human or a machine. Several areas of research  provide concepts for designing such workflows. \textit{Crowdsourcing and human computation} provide established approaches to decomposing and distributing work, coordinating contributions, and assuring quality at scale~\cite{quinn2011human,siorpaes2010human,lofi2014design}. \textit{Human--AI interaction} complements this perspective by examining how humans and AI systems interact and collaborate, including their respective roles, patterns of interaction, division of work~\cite{gomez2025human,hu2025designing}, and allocation of control and responsibility~\cite{feng2025levels}. More recently, Grunde-McLaughlin et al.~\cite{grunde2025designing} demonstrate how workflow techniques developed for crowdsourcing can be adapted to the design of LLM chains.
Rather than reviewing these fields separately, we use their overview and taxonomy papers to identify requrring questions concerning the design of human--machine workflows. We group closely related concerns, and organise them into four broader \textit{design dimensions}: (1) \textit{work decomposition and coordination}, (2) \textit{control and cognitive labour}, (3) \textit{quality assurance}, and (4) \textit{human participation and incentives}. Table~\ref{tab:hybrid-workflow-design-questions} operationalises these dimensions as seven design questions that distinguish related but separable workflow choices. We use ``design dimensions'' rather than prescriptions because these choices are context-dependent: the literature does not imply a universally optimal decomposition or level of automation, but provides a vocabulary for characterising how hybrid workflows are constructed. These dimensions and questions provide the conceptual basis for the coding scheme introduced in Section~\ref{sec:code}.

\begin{table}[t]
\centering
\small
\caption{Design questions for hybrid workflows.}
\label{tab:hybrid-workflow-design-questions}
\begin{tabular}{p{0.25\columnwidth}p{0.65\columnwidth}@{}}
\toprule
\textbf{Design question} & \textbf{Core question} \\
\midrule

\textbf{Decomposition}
& How do we decompose units of work? \\

\textbf{Coordination}
& How are those units connected? \\

\textbf{Allocation}
& Who performs each unit, and what cognitive function is required to perform it? \\

\textbf{Interaction}
& How do the agents exchange information or contributions? \\

\textbf{Control}
& Who has authority, and how independently can they act? \\

\textbf{Quality}
& How should the quality of intermediate and final outputs of units of work be assessed and improved? \\

\textbf{Incentivation}
& How should human workers be incentivised to contribute? \\

\bottomrule
\end{tabular}
\end{table}

\paragraph{Work Decomposition and Coordination.}\label{sec:dec}
%each seciton first describes why it is important and some proofs from literature, ending with the overview papers and what they bring

A foundational principle of human computation and crowdsourcing is that complex goals can often be made tractable by decomposing them into smaller units with sufficiently clear inputs, outputs, and dependencies. These systems therefore illustrate two related design problems: \textit{decomposition}, and \textit{coordination}. Decomposition determines the units of work, including their \textit{granularity}, which refers to the scope of the executable unit, and \textit{function}, which refers to what cognitive operation the worker is asked to perform. 
A key dimension of granularity is the distinction between microtasks---small, independently completable units with well-defined inputs and outputs that can be aggregated across multiple agents---and macrotasks, which require broader context, domain expertise, and longer completion times~\cite{cheng2015break}. \textit{Coordination}, in turn, determines how those units are related through ordering, dependencies, iteration, and aggregation. 

Little~\cite{little2010exploring} show that the way crowd work is organised affects the type of output produced. When workers see and improve the work of previous workers, responses are refined iteratively but may become anchored in earlier ideas. In contrast, when workers contribute independently, a broader range of alternative responses can be generated. For more complex work, Flash Teams show how modular tasks and handoffs can coordinate people with different levels of expertise~\cite{retelny2014expert}, while Retelny et al.~\cite{retelny2017no} show that complex, interdependent work may require participants to adapt the workflow as the work unfolds rather than follow a fully specified structure. 

Early workflow systems demonstrate several ways of decomposing and coordinating work. TurKit supports sequential and iterative human-computation algorithms in which later tasks operate on earlier worker's outputs~\cite{little2010turkit}; CrowdForge decomposes complex, interdependent work into subtasks whose outputs can subsequently be recombined~\cite{kittur2011crowdforge}; and Soylent's Find--Fix--Verify pattern separates problem identification, modification, and evaluation into distinct stages~\cite{bernstein2010soylent}. Moreover, subtasks may be coordinated sequentially, executed independently in parallel, repeated redundantly, or organised iteratively such that workers build on previous outputs. Overview papers such as Lofi et al.~\cite{lofi2014design} abstract recurring ways of decomposing and coordinating work into reusable patterns for hybrid workflows, while Grunde-McLaughlin et al.~\cite{grunde2025designing} provide a general characterisation of workflow design in terms of actors, subtasks, and architectures, including sequential, branching, redundant, dynamic and communicative structures.

\paragraph{Cognitive Labour and Control.}\label{sec:con}
Once work has been decomposed into subtasks, three related design questions concern how responsibilities are distributed across humans and machines: \textit{allocation}, \textit{control}, and \textit{interaction}. The first, \textit{allocation}, concerns which agent performs which subtask. This choice can be informed by differences in human and machine capabilities. Hemmer et al.~\cite{hemmer2025complementarity} conceptualise human-AI complementarity as arising from asymmetries in their capabilities, for instance humans and AI making different kinds of errors~\cite{steyvers2022bayesian}. Therefore, humans and AI may perform very differently across tasks. This suggests that hybrid workflows can exploit complementarity by allocating work according to these relative strengths. Importantly, combining human and AI contributions does not by itself guarantee better performance. Vaccaro et al.~\cite{vaccaro2024combinations}, for example, find that human-AI combinations do not consistently outperform the better-performing human or AI alone, and that their effectiveness depends on the task and the relative capabilities of the agents involved. For hybrid workflows, allocation therefore concerns deciding which subtasks are assigned to humans, machines, or both, given their respective capabilities and the requirements of each subtask. 

Allocation alone does not determine how human and machine contributions are combined. Workflow designers must also determine how much \textit{control} is delegated to machine steps. This is separate from the function assigned to it: two workflows may assign the same subtask to an AI system while giving it very different degrees of independence. The human--AI collaboration literature has long distinguished the \textit{type} of function being automated from its \textit{level} of automation. Parasuraman et al.~\cite{parasuraman2000model}, for example, distinguish different functions involved in information processing and task performance, which can be distributed between human operators and automated systems to varying degrees. More recent frameworks for LLM-based systems similarly distinguish roles according to the degree of human involvement, ranging from direct human operation to increasingly autonomous machine action~\cite{feng2025levels}. Thus, beyond identifying which agent performs a subtask when designing hybrid workflows, one must also consider the degree and form of human control over that agent's activity. 

A final consideration concerns how \textit{interaction} is designed: how information passes between workers, especially human and machine workers, and when each agent can contribute. Lofi and El Maarry~\cite{lofi2014design}, for example, distinguish hybrid workflow patterns in which humans provide inputs to train algorithms, refine machine-generated outputs, contribute judgments, or intervene when algorithmic confidence is low. Gomez et al.~\cite{gomez2025human} show that AI-assisted decision-making systems employ different interaction patterns, with humans frequently reviewing or acting on machine-generated outputs rather than contributing as equal partners. Hu et al.~\cite{hu2025designing} similarly characterise human--AI interaction in terms of recurring interaction structures ranging from all-at-once generation to mixed initiative co-creation, step-by-step interaction and post-generation polishing and refinement, in the context of creative generation with generative AI. Hybrid workflows may therefore differ even when tasks are coordinated in the same way, and the same tasks are allocated to the same agents: a human can sign off on an LLM output once, repeatedly provide feedback for its refinement, guide the LLM through dialogue or prompting, or be recruited only when the system encounters uncertainty. 

%check until here
\paragraph{Quality Assurance.}\label{sec:qua}
Distributed workflows introduce a further design question: \textit{how should the quality of intermediate and final outputs be assessed and improved?} Crowdsourcing and human computation provide a mature set of approaches such as output agreement, redundancy, multi-level review, iterative improvement, or automated checks~\cite{quinn2011human}. These mechanisms can broadly be distinguished by the way quality is improved: either through \textit{independent parallel judgments}, or \textit{redundancy}, where the same item or task is assigned independently to multiple contributors and output is merged, or through \textit{sequential evaluation and revision}, where output is refined iteratively. Redundancy preserves diversity in the solution space because contributors produce their responses independently rather than building on an existing solution. This also reduces risk of output being based solely on first ideas of a single agent with its inherent biases. It also makes disagreement observable and allows multiple responses to be compared or aggregated. Dawid and Skene's model~\cite{dawid1979maximum} provides statistical basis for the benefit of combining repeated judgments, as these account for differences in worker reliability. Snow et al.~\cite{snow2008cheap} found that employing multiple non-expert annotators and combining their outputs is a good strategy for NLP annotation. Across multiple workflow systems, aggregation is often combined with verification across multiple sequential stages and iterative improvement: Soylent~\cite{bernstein2010soylent}, for instance, separates generation from downstream verification, while in~\cite{little2010exploring}, iterative human--computation workflows include various evaluation and revision phases. 
Workflow structure alone does not determine how quality is controlled. For example, parallel execution can generate several solutions at the same time without comparing or aggregating them. In the same way, iteration may simply extend an existing artifact. We therefore distinguish between \textit{how work is coordinated} from \textit{how output quality is controlled}. 

\paragraph{Human Participation and Incentives.}\label{sec:inc}
Finally, hybrid workflows depend on whether the required human contributors can and will participate. Motivation is already a dimension of the human computation taxonomy of Quinn and Bederson~\cite{quinn2011human}, and it is particularly salient in semantic content creation. Siorpaes and Simperl~\cite{siorpaes2010human} identify several challenges for involving humans in semantic content creation: the human effort available for creating and maintaining semantic content is limited, many semantic technology tasks require specialised expertise, and the people performing this work do not necessarily receive the benefits produced by it. More generally, crowd work research treats motivation, reputation, task assignment, and job design as interconnected elements of sustainable workflow design~\cite{kittur2013future}. Empirical studies further show that incentive design cannot be reduced to payment magnitude alone: increased monetary rewards can affect participation and throughput without necessarily improving quality~\cite{mason2009financial}, whereas framing tasks in a way that makes them naturally interesting can also affect worker performance~\cite{rogstadius2011assessment}. Because recruitment and compensation are not reported in the technical workflow papers in our corpus (Section~\ref{sec:corpus}), we treat this dimension as contextual rather than include it in the structural annotation scheme.\\

Taken together, the abovementioned literature identifies a set of recurrent decisions that workflow designers must resolve. We operationalise these decisions in a coding scheme presented in Section~\ref{sec:code}. %\textit{Subtask type} and \textit{granularity} capture how work is decomposed; \textit{agent type} and \textit{agent cardinality} identify to whom work is allocated; \textit{user autonomy level}, \textit{interaction mode}, \textit{modality}, and \textit{medium} capture how control and interaction are organised; and \textit{structural patterns} represent how individual task units are composed into larger workflows. Finally, \textit{quality-control mechanisms} capture how workflows evaluate, aggregate, filter, or iteratively improve intermediate outputs. Section~\ref{sec:analysis} then analyses how concrete hybrid KE workflows instantiate the design choices identified above: how tasks are decomposed and connected, which cognitive functions are allocated to different agents and under what levels of human involvement, how interaction between human and machine agents is organised, and which mechanisms are used to assure quality.

\section{Coding Scheme}\label{sec:code}
We conduct a thematic analysis, drawing on established methodologies from prior work~\cite{grunde2025designing,naeem_stepbystep_2023,roberts_attempting_2019}. Three authors independently extracted and organised candidate codes from the overview papers discussed in Section~\ref{sec:design} (papers ~\cite{quinn2011human,gomez2025human,hu2025designing,siorpaes2010human,lofi2014design,lofi2014design,feng2025levels}) using an online digital whiteboard where teams can collaborate visually in real time (Miro board\footnote{\url{https://miro.com/}}). These were then iteratively refined through collaborative discussion to form a coherent coding scheme. The resulting scheme was piloted on two papers, following the thematic analysis methodology from Naeem et al. and Roberts et al.~\cite{naeem_stepbystep_2023, roberts_attempting_2019}, with issues informing further iterations. The coding scheme was iteratively refined throughout the paper annotation process (see Section~\ref{sec:ann}). Papers were annotated in monthly batches, with each batch followed by a joint discussion session in which annotators reviewed challenges, edge cases, and ambiguities encountered during coding. Insights from these discussions informed successive revisions to both the codebook and the annotation guidelines. 

The resulting codes operationalise the design dimensions outlined in Section~\ref{sec:design} and Table~\ref{tab:hybrid-workflow-design-questions}. At the node level, decomposition is characterised by subtask type and granularity, allocation through agent type, agent cardinality, and subtask type, control through user autonomy level, which also describes interactions between humans and LLMs, and interaction furthermore through interaction modality, mode, and medium. At the workflow level, structural patterns operationalise coordination, quality control, and interaction patterns (inductively derived after annotation, see Section~\ref{sec:patterns}) capture recurring allocation and interaction configurations across the workflow as a whole. Note that the coding scheme is not limited to representing sequential pipeline-style workflows: it can equally represent more dynamic designs in which an agent adapts the workflow at runtime. The final coding scheme is presented in Table~\ref{tab:codebook}. 

  \begin{table*}[h]
    \centering
    \caption{The hybrid workflow codebook. Codes are organised by category, on a node, edge, and workflow-level.}
    \label{tab:codebook}
    \begin{threeparttable}
    \begin{tabular}{|p{3.4cm}|p{7cm}|p{5.2cm}|}
    \hline
    \textbf{Category} & \textbf{Elements} & \textbf{Example} \\
       \hline
       \hline
    \multicolumn{3}{|l|}{\textbf{Node-level}} \\
    \hline
    \textbf{Subtasks}
    & Generate/Predict, Evaluate/Verify, Improve/Modify/Refine, Collect, Decide, 
    Focus/Filter, Partition,
  Merge/Aggregate~\cite{grunde2025designing,gomez2025human}
    & LLM extracts entities from text (\textit{Generate/Predict}) \\
    \hline
    \textbf{Granularity}
    & Microtask, Macrotask~\cite{grunde2025designing}
    & Validating a single triple (\textit{Microtask}), ontology design (\textit{Macrotask})\\
            \hline
    \textbf{Agents}
    & \textit{Human:} Expert, Engineer, Layperson \newline
      \textit{Machine:} LLM, NLP, System
    & LLM generates ontology classes (\textit{LLM}) \\
    \hline
    \textbf{Agent Cardinality} & Individual, Group/Crowd & Crowd of lay annotators annotate entities in text\\
    \hline
\textbf{Interaction}
    &\textit{User Autonomy Level:} Operator, Collaborator, Consultant, Approver, Observer~\cite{feng2025levels}.\tnote{*}\newline
   % \textit{Modality:} Text-based, Visual, Speech/Auditory, Physiological, Tactile~\cite{hu2025designing} \newline
      \textit{Mode:} Scripted, Interactive\newline
%\textit{Medium:} Graphical user interface, Natural user interface, Tangible user interface~\cite{hu2025designing}
    & Expert and LLM jointly review an ontology in a NUI (\textit{Collaborator, Text-based, Interactive, GUI}) \\
    \hline
        \hline
    \multicolumn{3}{|l|}{\textbf{Edge-level (metadata)}} \\ 
    \hline
    Distribution cardinality & 1:1, 1:n, n:1 & A task is distributed across a group of crowd workers (1:n) \\
    \hline
    \hline 
    \multicolumn{3}{|l|}{\textbf{Workflow-level (metadata)**}} \\ 
    \hline
      \textbf{Structural Patterns} 
    & Sequential, Redundant (Parallel, Iterative), Branching/Conditional~\cite{grunde2025designing,hu2025designing}
    & Experts discuss and refine ontology concepts collaboratively through feedback and iteration (\textit{Iterative})\\
      \hline
      \textbf{Quality Control \newline Mechanisms}
      & Iterative improvement, Automatic check, Aggregation methods, Quality
  filter, Multilevel review~\cite{quinn2011human}
      & LLM output validated by a machine before human review~\cite{quinn2011human}
  (\textit{Automatic check}); multiple annotators vote, majority wins
(\textit{Aggregation methods}) \\
  \hline
\end{tabular}
\begin{tablenotes}
\item[*] Centered around the roles a \textit{user} may take on when interacting with a system, where machine nodes can never be \textit{autonomous}, since there is always a human somewhere in the oversight chain. Based on~\cite{feng2025levels}.
\item[**] These patterns are not annotated but derived from the workflows. 
\end{tablenotes}
\end{threeparttable}
  \end{table*}

\subsection{Subtasks} Subtasks describe what a worker is asked to do within a workflow~\cite{grunde2025designing,retelny2017no,gomez2025human}. In KE, they correspond to operations over knowledge such as creating, changing, structuring, or validating semantic artifacts. We distinguish eight types:

\paragraph{Generate/Predict.} Generation or prediction subtasks involve the creation of novel knowledge artifacts---schema-level elements (classes, relations), instance-level content (entities, triples), or derived outputs such as competency questions, transformations, and explanations. LLMs can act as generative components~\cite{SHIMIZU2025100862,allen_et_al:TGDK.1.1.3} within KE pipelines with the objective of reducing human effort.

\paragraph{Evaluate/Verify.} Evaluation subtasks covers assessment of semantic artifacts for consistency, completeness, and correctness. This includes automated validation, for example by LLMs assessing ontology artifacts~\cite{tsaneva2024llm,paper_30}, by domain experts~\cite{paper_6}, or through crowd-based validation~\cite{mortensen2013ontology,acosta2018detecting}.  

\paragraph{Improve/Modify/Refine.} Improve subtasks focus on enhancing an existing artifact by correcting, extending, or restructuring its contents. Such refinement may follow an evaluation step and can be repeated iteratively, with later contributors building on earlier outputs~\cite{little2010exploring,bernstein2010soylent}.

\paragraph{Collect.} This subtask covers an agent gathering task-related information and providing it to another agent~\cite{gomez2025human}, such as a domain expert supplying context or example input data. 

\paragraph{Decide.} This subtask covers selection between alternative
actions or outcomes, closely coupled with conditional control flow. Decision subtasks act as coordination points that govern workflow progression and determine task allocation across agents, including delegation~\cite{gomez2025human}.

\paragraph{Focus/Filter.}  
Focus/Filter subtasks involve selecting relevant information from a broader set~\cite{grunde2025designing}, such as filtering low-confidence triples or pruning candidate outputs before downstream processing.

\paragraph{Partition.} Partition subtasks divide an artifact or dataset into smaller subsets that can be processed separately, for example by different agents. We distinguish this operation from \textit{redundant distribution}, where the same input is assigned to multiple agents. Redundancy is represented through distribution cardinality (1:n) rather than as a separate partitioning subtask.

\paragraph{Merge/Aggregate.} This subtask combines multiple incoming streams of data or information into one~\cite{quinn2011human} via various strategies such as majority voting or merging of outputs. 

\paragraph{Granularity.} We distinguish \textit{microtasks}---small, independently completable units requiring minimal context (e.g., validating a single triple)---from \textit{macrotasks}~\cite{cheng2015break,retelny2017no}, which involve multiple steps, broader context, and longer completion times (e.g., designing an ontology). Microtask-based approches have been applied specifically to knowledge engineering tasks, such as entity classification~\cite{bu2018using}.

\subsection{Agents.}
KE workflows involve two categories of workers. \textit{Human} workers contribute domain knowledge, contextual
understanding, and oversight, further categorised as
\textit{experts} (specialised domain knowledge, typically in
validation or schema design), \textit{engineers} (technical
expertise in KE systems and workflows), and \textit{laypersons}
(annotation or validation at scale with less specialised
knowledge).

\textit{Machine.} Machine workers automate or support subtasks:
\textit{LLM}-based workers use language model inference for language generation (e.g., GPT, Claude); \textit{NLP}-based workers use NLP tools and pretrained models (e.g., NLTK, spaCy, Hugging Face classifiers) for NLP tasks such as named entity recognition or text classification; and \textit{System}-level
workers execute rule-based or predefined operations.

\paragraph{User Autonomy Level (UAL).} UAL describes the extent
  to which an agent acts independently and how responsibility
  is distributed between human and machine~\cite{feng2025levels}.
  At decreasing levels of user involvement and thus increasing levels of machine autonomy: \textit{Operator}
  (human provides step-by-step instructions before or during
  runtime); \textit{Collaborator} (human and machine jointly
  perform tasks with shared responsibility); \textit{Consultant}
  (agent asks the user for expertise at runtime);
  \textit{Approver} (agent acts autonomously, human signs off
  on key decisions); \textit{Observer} (machine operates
  autonomously, human monitors and intervenes when necessary).

\paragraph{User Interaction Mode (UIM).} UIM describes whether the human is present at runtime (\textit{Interactive}: a human steers an agent as the task unfolds) or has pre-specified the task (\textit{Scripted}:  the agent executes pre-specified instructions without runtime human input). %Interactive subtasks, where the user is interacting during runtime, additionally carry a \textit{modality} (Text-based, Visual, Speech/Auditory, Physiological, Tactile) and \textit{medium} (Graphical User Interface, Natural User Interface, Tangible User Interface).

\subsection{Workflow Patterns}\label{sec:patterns}

\paragraph{Structural motifs.}
Structural motifs are derived automatically from the annotated graph. We distinguish: \textit{Sequential} chains (maximal directed paths where each interior node has exactly one forward in-edge and one forward out-edge); \textit{Parallel} blocks (two or more nodes sharing the same forward predecessor and successor); \textit{Conditional} branches (Decide nodes with at least one condition-labelled outgoing edge); \textit{Iterative} cycles (back-edges to earlier topological positions); and \textit{Redundant} execution (two or more Crowd/group-cardinality nodes in structurally parallel positions performing the same task on the same input).

\paragraph{Quality Control Mechanisms.}
 We focus on quality control mechanisms that can be derived from workflow structure: design choices that shape how tasks are coordinated. These can therefore be derived automatically from the workflow graphs. We distinguish five types: \textit{Iterative improvement} is present whenever a back-edge (iterative cycle) is detected. \textit{Automatic check} is detected when an Evaluate/Verify subtask is performed by a Machine agent. \textit{Aggregation methods} covers result aggregation (a Merge/Aggregate node with two or more forward incoming edges) and redundant aggregation (Crowd or group-cardinality nodes feeding a Merge/Aggregate, capturing majority voting and multi-annotator adjudication). \textit{Quality filter} is detected when a Focus/Filter node is preceded by an Evaluate/Verify node or assessment-typed edge. \textit{Multilevel review} is detected when two Evaluate/Verify nodes with different agent types appear in forward sequence.

\paragraph{Interaction Patterns.} Similarly to the control mechanisms, we focus on interaction patterns that can be derived from workflow structure. However, where structural and quality control patterns were defined before annotation, interaction patterns were inductively derived from recurring structures in the papers and agreed upon through discussion among the authors. Structural coordination patterns and quality control mechanisms are well-established in crowdsourcing and human computation research and have been discussed in the context of KE as well~\cite{quinn2011human,grunde2025designing,siorpaes2010human}. However, taxonomies of human-AI interaction have been proposed~\cite{gomez2025human,hu2025designing}, but for broader settings than LLM-based in KE workflows. Therefore, we derive five types from our workflows: \textit{Human review} is detected when a Human \textit{Evaluate/Verify}, \textit{Improve/Modify/Refine}, or \textit{Decide} node is reachable from at least one LLM node via a forward machine-only path (excluding interactive LLM nodes, since these are captured by the Dialogic pattern). \textit{Iterative HITL refinement} is an iterative cycle containing at least one LLM \textit{Generate/Predict} or \textit{Improve/Modify/Refine} node and at least one Human \textit{Evaluate/Verify} or \textit{Decide}
node. \textit{LLM self-refinement} is an iterative cycle where all nodes are Machine agents, at least one is an LLM, and at least one performs an \textit{Evaluate/Verify}, \textit{Decide}, or \textit{Improve/Modify/Refine} subtask. \textit{Delegation} is detected when a Machine \textit{Decide} node has conditional outgoing edges routing to both a Human and a Machine target. \textit{Dialogic} is detected on any LLM node annotated with Interactive involvement mode, capturing runtime human-LLM dialogue irrespective of graph position.

\section{Corpus Construction}\label{sec:corpus}
In this section, we build a corpus of hybrid KE workflows from the literature. Our approach follows three steps:

\begin{enumerate}
\item paper collection (Section~\ref{sec:pap});
\item paper annotation (Section~\ref{sec:ann});
\item workflow analysis with respect to the design dimensions of Section~\ref{sec:design} (Section~\ref{sec:analysis}).
\end{enumerate}

\subsection{Paper Collection}\label{sec:pap}
We collect papers describing concrete workflow implementations in KE, which form the annotation corpus. 

\paragraph{Paper selection process.}
We queried the ACM Digital Library and Scopus for papers between January 2022 and December 2025 with keywords concerning crowdsourcing, human--AI collaboration, LLM agents, and knowledge engineering. We additionally targeted key Semantic Web venues (ISWC, ESWC, SWJ, JoWS, TGDK) and incorporated relevant works known to the authors.

\paragraph{Inclusion and Exclusion Criteria.}
For our annotation set, we included peer-reviewed papers (short and long) that describe implemented workflows or pipelines involving hybrid human--AI collaboration in knowledge engineering.\\

\noindent \textbf{Inclusion criteria}
\begin{itemize}
    \item \textbf{Task scope:} The paper focuses on knowlegde engineering tasks, such as ontology development and management, ontology operations (e.g., alignment) or knowledge graph construction and curation. 
    \item \textbf{Human–AI interaction:} The paper describes workflows in which humans interact with LLMs or LLM-based agents (e.g., validation loops, iterative refinement, or collaborative modelling). 
    \item \textbf{Workflow description:} The paper provides a concrete description of the workflow, including stages or steps, agent roles, and/or system architectures that illustrate interactions between components, and explains how outputs flow between them or empirically studies these interaction patterns.
\end{itemize}
\noindent \textbf{Exclusion criteria}
\begin{itemize}
\item Fully automated systems without human involvement; purely algorithmic approaches without an explicit interactive workflow or system-level description; conceptual frameworks without implementation; non-peer-reviewed papers. 
\end{itemize}

\paragraph{Search Query.}
The following search query was used: 

{\scriptsize\texttt{[[[Abstract: "collaborati*"] AND [[Abstract: "llm*"] OR [Abstract: "language model*"]]] OR [[Abstract: "hybrid"] AND [[Abstract: "llm*"] OR [Abstract: "language model*"]]] OR [[Abstract: "human*"] AND [[Abstract: "llm*"] OR [Abstract: "language model*"]]]] AND [[Abstract: "knowledge graph*"] OR [Abstract: "knowledge engineering"] OR [Abstract: "ontolog*"] OR [Abstract: "linked data"] OR [Abstract: "lod"] OR [Abstract: "schema.org"] OR [Abstract: "linked open data"] OR [Abstract: "semantic web"]] AND [[Full Text: "workflow*"] OR [Full Text: "chain*"] OR [Full Text: "pattern*"] OR [Full Text: "pipeline*"]] AND [E-Publication Date: (01/01/2022 TO 11/30/2025)]}}

\paragraph{Results.}
Database queries returned 197 papers, which were distributed across all authors for relevance screening according to the inclusion and exclusion criteria described above, resulting in a final corpus of 25 papers. 

\subsection{Workflow Annotation}\label{sec:ann}
    
\paragraph{Annotation pilot.} Three authors piloted the annotation process on two papers using Google Sheets for nodes, edges, and metadata. The pilot revealed high cognitive load and a cold-start problem, prompting development of the \textit{FAIRWorkflows annotator}~\cite{stork2026fairworkflows}, a visual interface that reduces annotation cognitive load (Figure~\ref{fig:FAIRWorkflows-annotator}).

\paragraph{Annotation process.} Claude Code~\cite{anthropic2026claude} was used to bootstrap annotations from the selected papers following the annotation instructions and modeling rules (e.g., conditionals are always modeled with a Decide node and at
least one condition label on outgoing edges). Authors
performed pairwise validation of annotations in monthly batches, as mentioned in Section~\ref{sec:code}, with each batch followed by a joint discussion session in which annotators reviewed challenges, edge cases, and ambiguities encountered during coding. Insights from these discussions informed successive revisions to both the codebook and the annotation guidelines. 

 \begin{table}
  \centering
  \scriptsize
  \begin{tabular}{p{0.85cm}p{2cm}p{4cm}}
  \toprule
  \textbf{Category} & \textbf{Item} & \textbf{Value} \\
  \midrule
  \multirow{3}{*}{Dataset}
   & Papers & 25 \\
   & Nodes  & 276 \\
   & Edges  & 313 \\
  \midrule
  \multirow{5}{*}{Task}
   & KG Development&\cite{paper_2,paper_4,paper_6,paper_8,paper_9,paper_10,paper_11,paper_15,paper_16,paper_17,paper_18,paper_19,paper_20,paper_23,paper_28} (N=15, 60\%) \\
   & Ontology Development &\cite{paper_1,paper_3,paper_5,paper_12,paper_13,paper_25,paper_26,paper_27} (N=8, 32\%)
  \\
   & Ontology Operations &\cite{paper_21,paper_30} (N=2, 8\%) \\
  \midrule
  \multirow{12}{*}{Domain}
   & Cross-domain &\cite{paper_1,paper_2,paper_4,paper_6,paper_17,paper_21,paper_23,paper_25,paper_26,paper_30}
  (N=10, 40\%) \\
   & Manufacturing &\cite{paper_3,paper_5,paper_9,paper_12,paper_27} (N=5, 20\%) \\
   & Biomedicine &\cite{paper_16,paper_18,paper_20} (N=3, 12\%) \\
   & Cultural Heritage &\cite{paper_10} (N=1, 4\%) \\
   & Geology &\cite{paper_11} (N=1, 4\%) \\
   & Transportation &\cite{paper_13} (N=1, 4\%) \\
   & Education &\cite{paper_15} (N=1, 4\%) \\
   & Energy &\cite{paper_19} (N=1, 4\%) \\
   & Music &\cite{paper_17} (N=1, 4\%) \\ 
   & Legal &\cite{paper_28} (N=1, 4\%) \\
   & Material Science &\cite{paper_5} (N=1, 4\%) \\
   & E-commerce &\cite{paper_8} (N=1, 4\%) \\
  \bottomrule
  \end{tabular}
  \caption{Summary of the annotation dataset, including dataset statistics, task
  distribution, and domain coverage.}
  \label{tab:summary}
  \end{table}
  
\paragraph{Validation.} Each paper was independently
validated by two authors; discrepancies were resolved through
discussion, as mentioned above. Additionally, an automated
validation script checked compliance with seven structural
constraints (e.g., each Decide node has at least one
condition-labeled outgoing edge; all machine nodes have to have an
explicit UAL and UIM; all nodes carry a paper quote with
page number). Moreover, all annotations were manually inspected after all annotations were validated, to check for mistakes and ensure coherence across annotations
via a validation dashboard (see Figure~\ref{fig:validation-dashboard} in the Appendix). The annotated dataset, codebook, workflow representations, and analysis
code produced as part of this study are publicly available in the HIW4KE
GitHub repository at \url{https://github.com/lisestork/HIW4KE}.

\subsection{Overview} Table~\ref{tab:summary} provides an overview of the final corpus: for statistics, domain spread, and task distribution.

\section{Workflow Analysis}\label{sec:analysis}

This section analyses the corpus of workflows (Section~\ref{sec:corpus}) along the dimensions outlined in Section~\ref{sec:design}. The focus of our analysis is  on characterising patterns within the corpus rather than estimating their occurrence across the broader field. 

\subsection{Work Decomposition and Coordination}\label{sec:wf-design}

\begin{figure}
  \centering
\includegraphics[width=1\columnwidth]{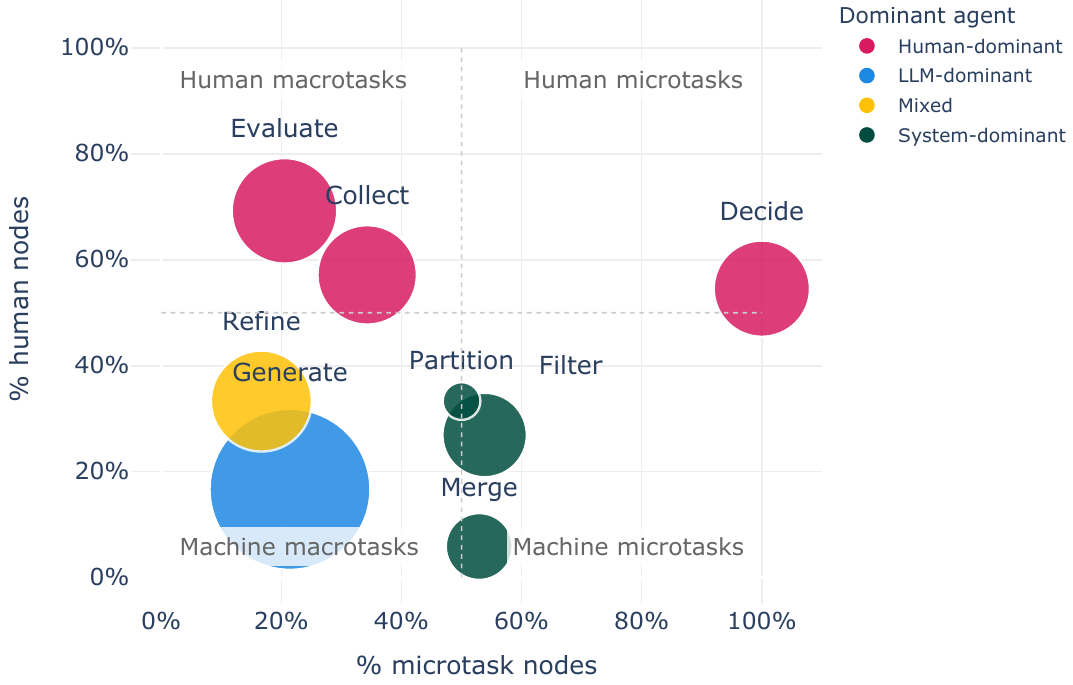}
  \caption{Subtask type by proportion of microtask nodes against the proportion of human nodes, with bubble size proportional to node count. Note: Decide nodes are coordination mechanisms rather than distinct cognitive tasks; we model them to make coordination mechanisms explicit and thus treat them as microtasks by definition.}
  \label{fig:granularity}
\end{figure}
\subsubsection{Work Decomposition and Cognitive Function}\label{sec:decomposition}
%the design dimension in section 3 discusses decomposition as a function of granularity and function: how small do we decompose the task and with what function. COordination talks about how these subtasks are organised (redundantly, sequentially, iteratively, etc) 
Macrotasks require integration across sub-steps, contextual understanding, and often domain expertise, whereas microtasks are independent tasks with a clear, fixed scope, and in principle can be aggregated across multiple agents. In the corpus, we find that task decomposition happens mostly at the level of KE methodology steps rather than at the level of individual operations, leaving LLM generation and evaluation steps mostly as macrotasks, see Figure~\ref{fig:granularity}. In the corpus, 63\% of nodes are macrotasks and 29\% microtasks (excluding \textit{Decide} nodes, which are modeled as explicit nodes to represent conditional routing, rather than being actual separate tasks). 

In  cases where workflows employ multiple human non-expert workers, such as in FolkScope~\cite{paper_23} and \cite{paper_8}, workflows seem to implement evaluation as an explicit microtask: FolkScope assigns crowd workers independent binary votes on plausibility and a 4-level scale for typicality, each with a fixed scope and aggregatable output; \cite{paper_8} has workers assign yes/no/unsure labels per knowledge candidate, followed by a judgment step for flagging disagreements. The same decomposition logic is however rarely applied to LLM generation and evaluation steps or expert-driven evaluation steps in hybrid KE workflows. There, task decomposition seems to happen on a larger scale, following KE methodological steps. NeOn-GPT~\cite{paper_26} for instance follows the NeOn methodology steps in sequence, from CQ generation to validation, and all generation nodes are macrotasks with no further decomposition. OntoChat~\cite{paper_25} goes further than NeOn-GPT: it similarly decomposes tasks with respect to ontology engineering methodological stages, but inserts explicit human checkpoints within each stage. However, even in OntoChat, LLM generation steps remain macrotasks. 

Figure~\ref{fig:granularity} further demonstrates this finding. From the plot, we see that generation, evaluation, and refinement steps cluster in the left two quadrants: these are most often designed as macrotasks performed by humans or LLMs in a single step, with minimal decomposition into atomic sub-operations. These are cognitively demanding steps that require creativity, domain knowledge, and context. 

The predominance of macrotasks for generation and evaluation shows that task decomposition is still underexplored in collaborative KE workflows. Crowdsourcing research has long demonstrated the value of finer decomposition: CrowdForge~\cite{kittur2011crowdforge}, for instance, showed that partitioning complex tasks into typed sub-steps yields higher quality output; and Retelny et al.~\cite{retelny2014expert} showed these benefits are also seen in settings were commonly experts are needed. Interestingly, LLM prompting research has independently arrived at the same conclusion: decomposed prompting~\cite{khot2023decomposed} and AI chains~\cite{wu2022ai} show that breaking complex LLM tasks into smaller sub-steps improves quality and error detection. Finer decomposition makes cognitive function explicit: rather than a single 'evaluate' step, a decomposed workflow names what is being assessed, by whom, and against what criterion. This makes each operation independently inspectable. 

In human--AI collaborative workflows, decomposition determines not only output quality but also where in the process the human can intervene. Techniques such as chain-of-thought prompting and decomposed prompting improve LLM output by structuring internal reasoning into sub-steps, but the human often receives a completed artifact at the end of the chain: a set of ontology classes, a list of CQ questions, a populated KG, and can only provide feedback at that level. Decomposing these macrotasks into smaller tasks with clearer scopes, requirements, and validation strategies, may enable more targeted human oversight, reducing cognitive effort required of domain experts at each step, allowing errors to be detected and corrected before they propagate into downstream artifacts.\\   

\noindent \textbf{Findings:} The predominance of macrotasks for generation and
evaluation shows that task decomposition is still underexplored in collaborative KE workflows. Introducing task decomposition allows targeted human oversight and independent validation and might therefore be an avenue to consider.

% \noindent \textbf{Design question:} \textit{at what granularity should LLM generation and evaluation steps be decomposed?} Decomposition should be fine enough to enable targeted human oversight and independent validation, but not so fine that the overhead outweighs the benefits of automation. 

\subsubsection{Work Coordination}\label{sec:coordination}
\begin{figure}
  \centering
  \includegraphics[width=1\columnwidth]{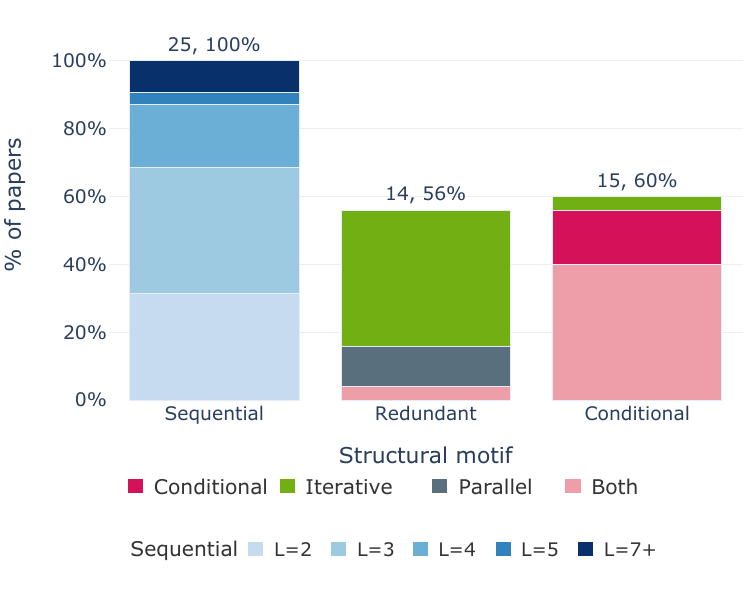}
  \caption{Bar plot representing frequencies of workflow structural motifs. Some motifs overlap; these are stacked together in a single bar. For sequential motifs, we additionally indicate chain length (L).}
  \label{fig:architectures}
\end{figure}

Sequential chains are the dominant structural motifs (see Figure~\ref{fig:architectures}): every paper from the corpus ($n=25$) follows a predominantly linear pipeline in which each step feeds directly into the next. Most chains are short---length 2 or 3---though some are long: NeOn-GPT~\cite{paper_26} runs a multi-step automated ontology generation pipeline following NeOn methodology phases, and AutoMAxO~\cite{paper_20} and~\cite{paper_8} both span 8-node sequential chains\footnote{Node counts depend on the granularity at which workflow steps are described in a paper, and encoding these may introduce some variety between annotators. However, structural conclusions are robust to such variations: a sequential, parallel or iterative motif remains detectable regardless of how finely its constituent steps are subdivided. Moreover, all steps described by the authors are encoded, so workflow granularity largely reflects the level of detail provided by the authors.}. 

Conditional branching is the primary mechanism through which the annotated workflows adapt to intermediate results, appearing in 15 of 25 papers (60\%). Two types of branching are mostly present. The first type is the \textit{automated quality gate}: an automated check that determines whether output meets a threshold. If it does not, output is routed to a repair step before passing to the next phase. For example, NeOn-GPT~\cite{paper_26} branches on syntax correctness. SCICERO~\cite{paper_6} branches on agreement between a validator and an LLM, and the HAV methodology~\cite{paper_13} branches on reasoner output. The second type is \textit{human approval}: a human evaluates the current output and decides to accept it or send it back for further refinement. ExtracTable~\cite{paper_2} branches on user acceptance of extracted data, and OntoChat~\cite{paper_25} and SCHEMA-MINERpro~\cite{paper_5} both branch each workflow stage on expert satisfaction before advancing to the next stage. Both mechanisms introduce decision points that allow the workflow to adapt as the work unfolds. However, this adaptation remains constrained: branching conditions and possible routes are fully specified at design time by knowledge engineers. Domain experts, who might encounter domain complexity during workflow runtime have no way of adapting the workflow in case of issues, or might not even consider adaptation due to how the workflow is constrained.

Redundancy is present in 14 out of 25 papers (56\%) , but takes a predominantly iterative form ($n=11$) rather than a parallel one ($n=4$). In iterative redundancy, the same artifact is exposed repeatedly to evaluation and revision until quality criteria are met. Examples include the multi-agent architectures of OntoGenix~\cite{paper_1}, the automated syntax and consistency repair loop in NeOn-GPT~\cite{paper_26}, and the multi-stage quality monitoring pipeline of~\cite{paper_18}. In parallel redundancy, the same input is dispatched to multiple agents simultaneously, and their outputs are later aggregated or compared for agreement. FolkScope~\cite{paper_23} collects three votes per assertion to compute a plausibility score (and five for typicality);~\cite{paper_8} assigns each knowledge candidate to two independent annotators and resolves disagreements via a final vote; ~\cite{paper_9} has five fault maintenance experts independently review the correctness of the extracted KG content. In the adaptive learning pipeline~\cite{paper_15}, expert involvement is triggered conditionally: a decision node routes to experts only when automated conflict checks fail, after which experts validate the knowledge entry.
As Little~\cite{little2010exploring} showed in crowdsourcing settings, when workers see and build on previous outputs, responses are refined but may become anchored in earlier ideas. When workers contribute independently, a broader range of alternatives is generated. As parallel redundancy is rarely applied, and never in LLM generation steps, this might be an avenue to consider.

Taken together, our finding links to the decomposition finding from Section~\ref{sec:decomposition}, as parallel exploration would require outputs fine-grained enough to be independently compared and aggregated. As long as generation and evaluation steps remain macrotasks, parallel redundancy is difficult to implement meaningfully. Comparing two independently generated ontologies or knowledge graphs is a complex alignment problem in itself, whereas comparing two candidate extracted triples or two competency question formulations is tractable and can be evaluated by a human expert or automated validator.\\

\noindent \textbf{Findings:} Conditional branching and iterative redundancy are used for quality control. Parallel redundancy is rarely applied, and never in LLM
generation steps, whereas there can be benefits to exploration (parallel redundancy) over exploitation (iterative redundancy). Therefore, this might be an avenue to consider.\\

% \noindent \textbf{Design question:} \textit{how should coordination structures be designed to support both workflow efficiency and runtime adaptation?} Exploitation over exploration, limiting domain experts to refining individual outputs rather than generating and comparing multiple alternatives. Parallel coordination of fine-grained outputs remains underexplored and may offer opportunities for improving output diversity and quality assurance in KE workflows. 

\subsection{Cognitive Labour and Control}\label{sec:labour}

\begin{figure*}
  \centering
\includegraphics[width=0.65\textwidth]{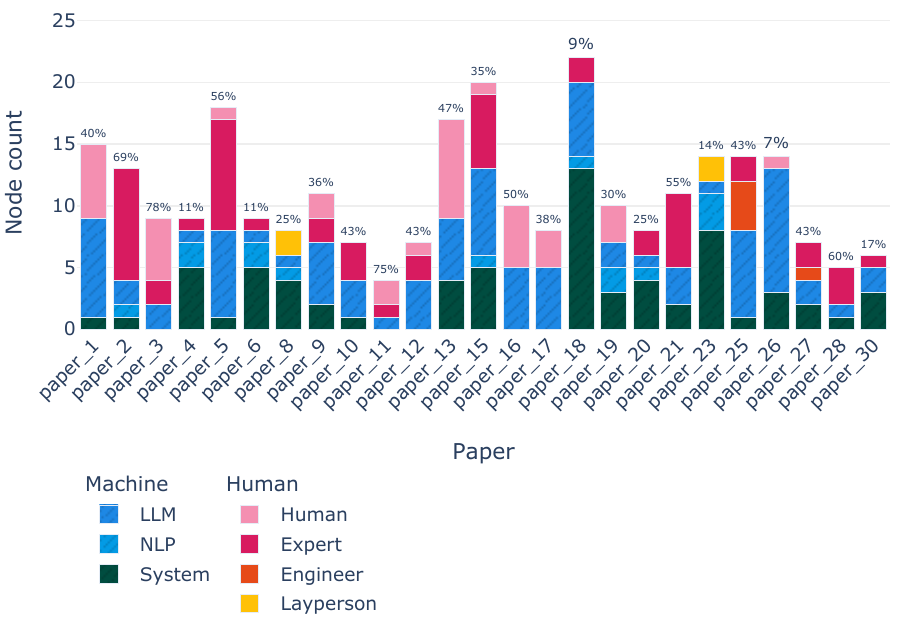}
  \caption{Distribution of agent types per paper, with \% of human nodes. In case no subtype was mentioned in the paper, we use the general category.}
  \label{fig:per-paper-involvement}
\end{figure*}

\subsubsection{Allocation.}
\begin{figure}
  \centering
\includegraphics[width=1\columnwidth]{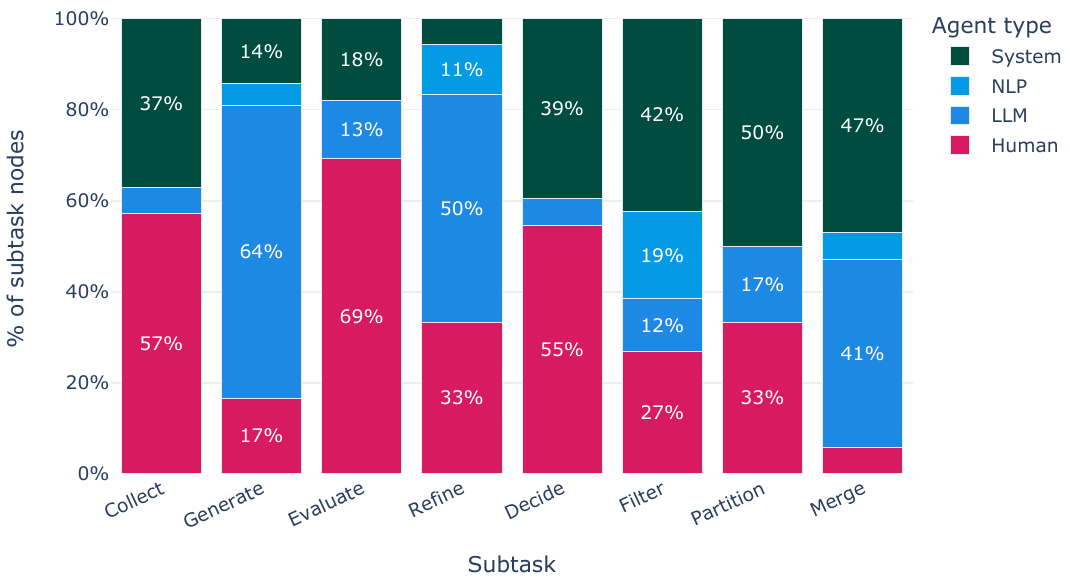}
  \caption{Agents and the subtasks in which they are involved across all workflows.}
  \label{fig:labour}
\end{figure}

Across the 25 extracted workflows, machines account for 63.4\% of the workflow nodes (175 machine vs 101 human nodes), and the degree of human involvement varies substantially across papers (Figure~\ref{fig:per-paper-involvement}), from 7\% human nodes (\cite{paper_26}, an almost fully automated generation pipeline) to 78\% (\cite{paper_3}, an expert-led workflow). Moreover, they occupy distinct positions. As Figure~\ref{fig:labour} shows, the division is complementary: LLMs are the dominant agents for
generating content (64\% of \textit{Generate/Predict} nodes) and refinement (50\% of \textit{Improve/Modify/Refine} nodes), while
humans focus on evaluation (69\% of \textit{Evaluate/Verify}
nodes), data and information collection (57\% of \textit{Collect} nodes), and decision-making (55\% of \textit{Decide}).  In NeOn-GPT~\cite{paper_26} for instance, an LLM generates an ontology draft from a domain description in multiple generation steps, by first extracting competency questions, and subsequently extracting entities and relationships. In OntoChat~\cite{paper_25}, an LLM generates a list of CQs after a user story is provided by the user. It then first performs a refinement step (e.g., splitting CQs or abstracting away entities) before presenting the result to a user. In~\cite{paper_11}, domain geoscientists review extracted entities and relationships against their expert knowledge, and in~\cite{paper_3}, an expert on semiconductors first collects information from standards documents before prompting an LLM. Lastly, in terms of decision making, OntoChat~\cite{paper_25} asks an ontology engineer questions about the soundness of generated CQs, which the human then can accept or rejects.

These differences between roles LLMs are employed for and humans take on makes sense, and is in line with Hemmel~\cite{hemmer2025complementarity}, who indicate that humans and AI each have access to different types of information, and different mechanisms of processing that information, and therefore employing them in complementary roles is useful.\\

\noindent \textbf{Findings:} Our corpus suggests that in hybrid KE workflows, there is an allocation of labour where humans dominate subtasks requiring contextual grounding, tasks that depend on tacit knowledge and real-world understanding, while LLMs take over tasks that leverage their capacity for large-scale language processing, such as information extraction or information transformation from free text to formal structures. However, these patterns appear to reflect emerging practice more than an allocation based on systematic comparative evidence. Moreover (as we learn from Section~\ref{sec:control} and~\ref{sec:interaction}), subtasks are rarely allocated to hybrid teams, where AI and humans collaboratively execute a subtask. Developing and empirically testing principles for allocating KE tasks according to cognitive demands and agents' relative capabilities, as well as identifying when collaborative execution is preferable to allocating a task to either agent alone, is therefore a useful avenue for future research. 

%check 
\subsubsection{Control.}\label{sec:control}
Gomez et al.~\cite{gomez2025human} found that human--AI collaboration is rarely truly collaborative, with humans most often appearing in reviewing or approving roles rather than joint contributors. In our corpus, we find that human involvement is overwhelmingly structured as an \textit{operator} relationship with machine nodes: 99\% of machine nodes carry an Operator UAL (based on the autonomy spectrum of McDonald and Zhang~\cite{feng2025levels}), with Collaborator UAL entirely absent, indicating that the human specifies the task either at design time through prompt and workflow configuration, or at runtime through interactive input. In~\cite{paper_3} for instance, instructions are given at runtime, where domain experts each time assess the output of an LLM, and prompt it interactively to produce subsequent steps of the ontology. In NeOn-GPT~\cite{paper_26}, a knowledge engineer translates steps in the NeOn methodology to prompts that make up the workflow before runtime. OntoChat~\cite{paper_25} is the single non-operator case in the corpus, as an LLM adopts a consultant role during requirements elicitation: rather than the human directing the LLM, the LLM guides the human through a structured interview to surface domain knowledge.

Truly collaborative configurations, in which human and machine contribute jointly to the same output, are not found in our corpus. This can mean that hybrid KE workflows are, so far, by design \textit{human-in-the-loop} rather than \textit{human-on-the-loop}~\cite{cheruvu2026human}: humans are embedded in the workflow as required participants at discrete points in the workflow rather than supervising a more autonomous system from the outside. Whether this reflects an appropriate allocation of cognitive effort, or a design convention that could be relaxed as LLM reliability improves, is a question we return to in Section~\ref{sec:discussion}.\\

\noindent \textbf{Findings:} In our corpus, machine subtasks are designed mostly by humans. Truly collaborative configurations, or tasks designed by automated agents, are absent. Therefore, developing and empirically testing truly collaborative execution is an interesting avenue for future research.

%check 
\subsubsection{Interaction}\label{sec:interaction}

  \begin{figure*}
      \centering
      \includegraphics[width=\textwidth]{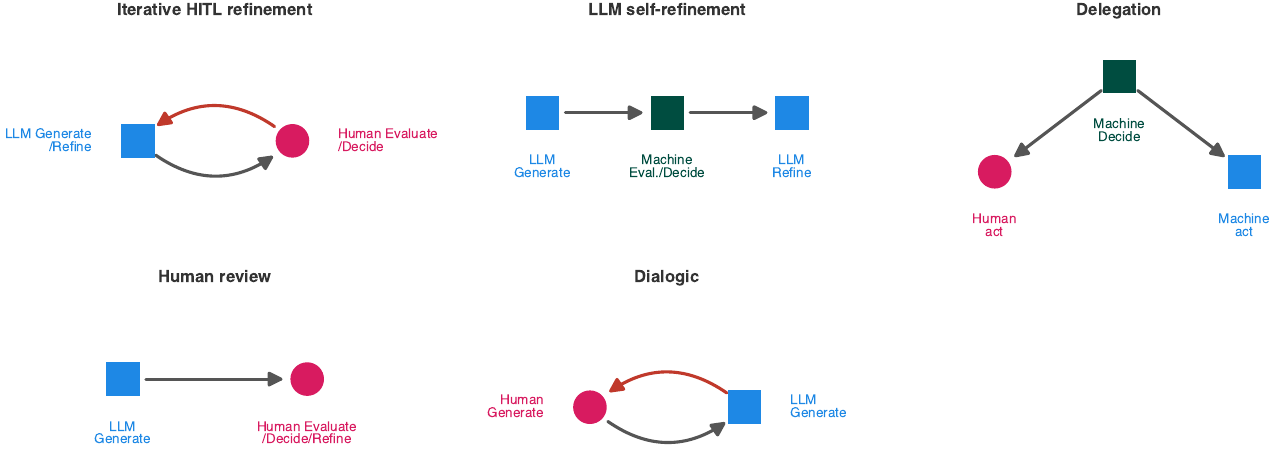}
      \caption{Schematic of the five LLM interaction patterns identified in the corpus. Human nodes are shown as pink circles, and LLM nodes as blue squares. Back-edges (red arrows) indicate iterative loops. Subtask labels follow the codebook, except for the delegation pattern where `act' can substitute any human or LLM subtask.}
      \label{fig:llm-pattern-motifs}
  \end{figure*}

  \begin{figure*}
      \centering
      \includegraphics[width=0.7\textwidth]{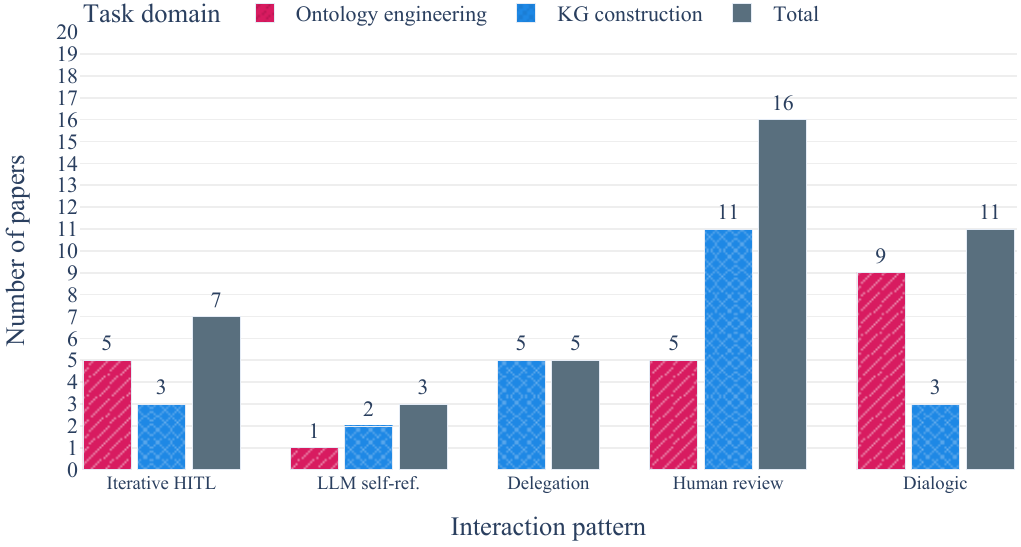}
      \caption{Distribution of interaction patterns across KE task domains, indicating during which task domains these patterns occur. Counts reflect the number of papers in which each pattern occurs per KE task domain and in total, and multiple patterns can co-occur within a single paper.}
      \label{fig:llm-patterns-by-task-domain}
  \end{figure*}

    \begin{figure*}
      \centering
      \includegraphics[width=0.8\textwidth]{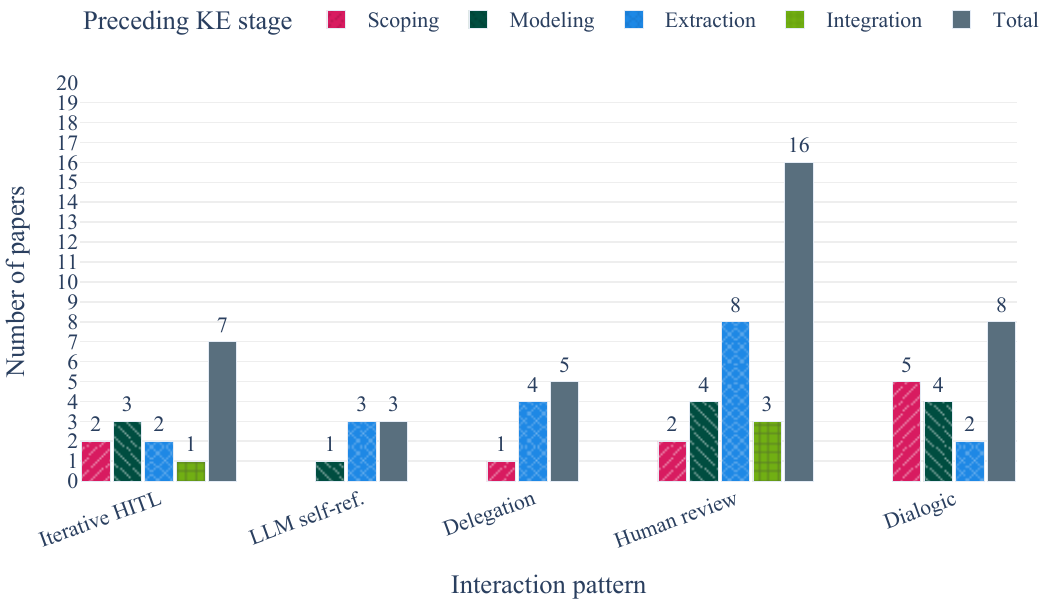}
      \caption{Distribution of interaction patterns across KE tasks, indicating after which KE task these patterns occur. Counts reflect the number of papers in which each pattern occurs per KE task and in total, and multiple patterns can co-occur within a single paper.}
      \label{fig:llm-patterns-by-predecessor-phase}
  \end{figure*}

We identified five recurring patterns describing how LLMs and humans are collaboratively integrated into KE workflows (see Figure~\ref{fig:llm-pattern-motifs},  Figure~\ref{fig:llm-patterns-by-task-domain}, and Figure~\ref{fig:llm-patterns-by-predecessor-phase}). The interaction patterns are descriptive rather than prescriptive, assuming there are more optimal configurations that are currently not explored, and range from almost entirely automated multi-step pipelines (LLM self-refinement, or full-pipeline generation, with human evaluation only at the end), to dialogues between humans and LLMs. The most common workflows patterns are \textit{human review} ($n=16$) and dialogic ($n=11$). The patterns resemble those described by Gomez et al.~\cite{gomez2025human} and Hu et al.~\cite{hu2025designing}, but for KE tasks: Dialogic resembles Hu et al.'s mixed-initiative co-creation, and Gomez et al.'s user-guided dialogic refinement, which also overlaps with our Iterative HITL refinement pattern. 

\paragraph{Iterative HITL refinement.} In 7 papers in total we see iterative human-in-the-loop refinement, slightly more present in ontology engineering and design phases (see Figure~\ref{fig:llm-patterns-by-task-domain}). After human evaluation, output is returned to the LLM for revision and generation of new content, until the output quality is sufficient. It appears to occur after all four phases: scoping, modeling, extraction and integration (see Figure~\ref{fig:llm-patterns-by-predecessor-phase}). In this pattern, the LLM is creating or designing a knowledge artifact and human feedback is used to steer the result. 

OntoGenix~\cite{paper_1}, for example, uses a multi-agent architecture where planning, generation, and critique components are used to iteratively refine ontology quality with human oversight, where ChatGPT-4 Turbo generates an initial ontology from chunked standards documents; domain experts evaluate the result and, when it falls short of quality standards, provide detailed corrective feedback that is fed into a new LLM generation pass. The semiconductor standards methodology~\cite{paper_3} follows the same structure: ChatGPT-4 Turbo builds a detailed ontology from document prompts; when domain experts find results that lack clarity or relevance, they provide feedback that drives a new generation pass. This pattern corresponds to Hu et al.'s~\cite{hu2025designing} \textit{refining/tweaking} workflow, and Gomez et al.'s~\cite{gomez2025human} \textit{user-guided interactive adjustments}. 

\paragraph{LLM self-refinement.} LLM self-refinement is used, but least often ($n=3$). In this pattern, the LLM evaluates and revises its own output without human intervention (LLM-as-a-judge~\cite{zheng2023judging}, or the critic-generator architecture~\cite{madaan2023neurips-selfrefine}). It is the only pattern that does not include a human node, and the pattern mostly follows an extraction phase (see Figure~\ref{fig:llm-patterns-by-predecessor-phase}) in KG contruction (see Figure~\ref{fig:llm-patterns-by-task-domain}). In all paper workflows it co-occurs with a human--LLM interaction pattern. Therefore, this pattern raises the question of when LLM self-refinement is sufficient, and when human oversight is needed. In NeOn-GPT~\cite{paper_26}, for instance, structured prompts are created to support each phase of the NeOn Methodology Framework, meant for enhancing
user guidance for ontology development. An LLM generates content, which is then refined again by an LLM after automated tools (e.g., HermiT, OOPS) perform checks for syntax errors, logical inconsistencies, and pitfalls, detected by  and corrected by GPT-3.5 without further human involvement. No human involvement is needed, as these checks can occur iteratively until all inconsistencies or pitfalls are resolved. 
In OntoGenix~\cite{paper_1}, an LLM generates an RML mapping from a CSV dataset and a previously built ontology, and materialises it into a KG. Any RML errors are identified and sent back to an LLM to refine the mapping. In the biomedical construction pipeline of~\cite{paper_18}, the system detects structural gaps in the generated biomedical KG using domain logic rules (e.g., a researcher affiliated with a clinical trial investigating a disease should be associated with grants targeting that disease), proposes 
corrections, and the LLM validates each proposed correction before it is applied. In all these cases, deterministic tools detect errors, and the LLM corrects them autonomously.  

\paragraph{Human review.}
Human review is the most common pattern ($n=16$). It covers (1) single LLM steps that humans then review, correct, or approve, and (2) longer chains of machine nodes (with at least one LLM step) with a human appearing only at the end of the workflow as a reviewer. This pattern is similar to \textit{HITL refinement}, but human feedback is only used for validation, not to refine the result. Instead, it is more commonly used to transform/model or extract information from existing text (see Figure~\ref{fig:llm-patterns-by-predecessor-phase}). The pattern is found predominantly in KG development (see Figure~\ref{fig:llm-patterns-by-task-domain}), where extraction targets are likely well defined so that
their extraction can be fully delegated. \cite{paper_28} uses GPT-4 to extract legal information from court documents, which legal experts compare against manual annotations. The NSAI geochemical workflow~\cite{paper_11} uses GPT-4o to process deposit type descriptions for KG construction, with geoscience experts reviewing extracted relationships.
FolkScope~\cite{paper_23} runs an automated
data collection pipeline, followed by LLM generation of e-commerce buyer intentions, followed by two rounds of crowd annotation for annotating intentions to create an intent
KG. Lastly, AutoMAxO~\cite{paper_20} runs an OntoGPT/SPIRES pipeline and, after curator review, accepts only a small percentage of retrieved triples. 

\paragraph{Delegation.}
Delegation ($n=5$) is exclusively associated with KG construction (see Figure~\ref{fig:llm-patterns-by-task-domain}), and is used for validation, following mostly extraction phases (see Figure~\ref{fig:llm-patterns-by-predecessor-phase}). In this pattern, the workflow is branched by a machine decision node: when automated checks pass, processing continues automatically; when they fail or confidence is low,
control is handed to a human expert. Interestingly, in only one of these cases the LLM is the one that performs the delegation. In the other cases, the delegation is implemented by a \textit{System} node that applies a predetermined criterion. SCICERO~\cite{paper_6} is the clearest example for \textit{System} delegation: automated validators process extracted triples, after which an LLM re-evaluates them. A decision node then checks for agreement, and when the LLM agrees with the automated validators, triples are merged directly. However, when both disagree, a human expert is brought in to judge. 
OntoGenix~\cite{paper_1}  is the single case where the LLM delegates: after iterating on ontology mapping errors autonomously, the LLM routes to a human domain
expert only if errors remain. The adaptive learning pipeline~\cite{paper_15} uses conditional
expert annotation: after automated constraint validation, the system routes to human annotation only when constraints fail. 
\cite{paper_18} contains multiple delegation nodes, each monitoring a different processing stage and routing to human review only when specific quality conditions are not met. 
This pattern relates to the \textit{Delegation} pattern by Gomez et al.~\cite{gomez2025human}, who point out it can be explored better how tasks are delegated, as they are often `blindly' allocated to an AI agent. Our findings suggest that involving an LLM as a delegator remains rare, whereas it would be valuable to use LLMs for delegation when quality checks are content-based, for instance checking if a triple is plausible given a domain context.  

\paragraph{Dialogic.}
Dialogic interaction is the second most common pattern ($n=11$), and is interestingly mostly associated with ontology engineering
tasks ($n=9$, see Figure~\ref{fig:llm-patterns-by-task-domain}) and follows mostly scoping and modeling tasks (see Figure~\ref{fig:llm-patterns-by-predecessor-phase}). This makes sense, as these tasks are the most open-ended and underdetermined, and likely requires direct interaction to steer the process. OntoChat~\cite{paper_25} is the most elaborate example: domain experts and LLM agents collaborate across multiple stages, eliciting user stories, generating CQs from user stories, refining CQs, and using CQs to test draft ontologies, all through a conversational interface. It is also the only case where dialogic interaction is
LLM-guided; where the human takes a consultant role, shifting more responsibility to the
agent. All other cases are human-guided, where the human takes on the operator role, most
often prompting LLMs to take certain actions. Examples of these are the HAV drifter
profile work~\cite{paper_13}, which uses structured prompting across seven phases where
human and LLM alternate roles in ontology building. OE-Assist~\cite{paper_30} supports
ontology engineers with a conversational assistant. The semiconductor standards
methodology~\cite{paper_3} and SCHEMA-MINERpro~\cite{paper_5} involve sequential,
human-guided LLM interactions for ontology construction and grounding. Lastly, in~\cite{paper_16}, an LLM chatbot conducts structured interviews with participants about depression stigma.\\

%In~\cite{paper_27}, the human guides the LLM through ontology definition steps.
%In NeOn-GPT~\cite{paper_26}, the workflow contains structured prompts designed before
%runtime at each phase of the NeOn Methodology Framework, but the workflow executes largely automatically from those prompts, but the authors mention that the workflow supports user-guided ontology development. 
%Our findings support Gomez et al.'s~\cite{gomez2025human}, finding that humans most often appear in reviewing or approving roles rather than as equal collaborators. This reviewing position is also where automation bias is more likely to happen, as reviewers may come to favour machine generated outputs over their own judgments and omit checks that would surface its errors \cite{parasuraman2010complacency}.\\

\noindent \textbf{Finding:} The patterns we find in our corpus confirm Gomez et al.'s~\cite{gomez2025human} finding that in human--AI interaction, humans most often appear in reviewing or approving roles rather than as equal collaborators. Exploring more collaborative roles for humans therefore presents an interesting avenue for future research.  Moreover, the delegation currently occurs exclusively for validation driven by quality measures, and could be extended to explore how agents delegate tasks based on cognitive function.

\subsection{Quality Assurance}\label{sec:qa}

\begin{figure}
  \centering
\includegraphics[width=1\columnwidth]{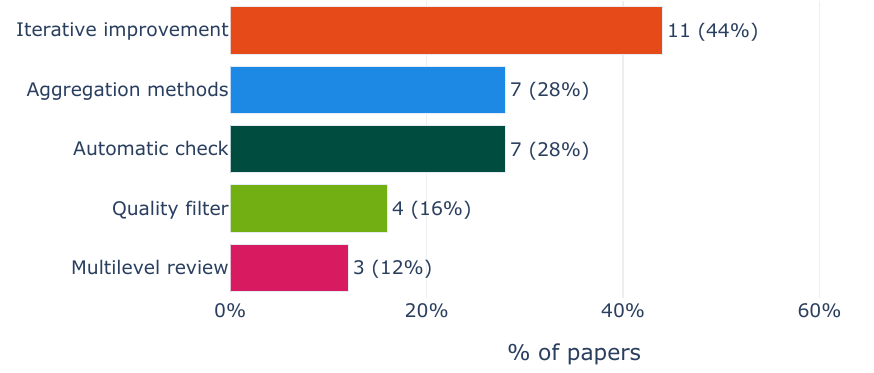}
  \caption{Bar plot representing frequencies of quality assurance mechanisms.}
  \label{fig:qa-mechanisms}
\end{figure}

 Quality assurance mechanisms we defined are present in 19 of 25 papers (76\%), though the distribution across mechanism types is uneven (see Figure~\ref{fig:qa-mechanisms}). 

 \paragraph{Iterative improvement.} The dominant quality mechanism found is iterative improvement ($n=11$, 44\%): the workflow loops back to an earlier generation step when output fails evaluation, repeating until quality criteria are met. NeOn-GPT~\cite{paper_26} is an example, chaining three such iterative refinement loops. In one, error messages from an automated ontology pitfall scanner OOPS~\cite{poveda2014oops} fed back to GPT-3.5 for correction. OntoGenix~\cite{paper_1} uses an agent to intercept mapping failures, which are routed back to a repair agent until no more errors persist.
 
 \paragraph{Automatic checks.} Present in 7 papers (28\%), automatic checks control progression through the workflow using external validators. In KE workflows, they act as syntactic or logical verification (e.g., HermiT, OOPS).

 \paragraph{Multilevel review.} Three papers (12\%) structure review using sequential human involvement. SCICERO~\cite{paper_6} presents the clearest case: automated ontology validators first filter triples. An LLM then re-evaluates border cases, and a human expert provides the final judgment in cases when the automated layers disagree. The HAV methodology~\cite{paper_13} first uses automated structural metrics (OntoMetrics~\cite{lantow2016ontometrics}), proceeds with human semantic similarity assessment, to end with a final domain expert validation during the final review stage.

 \paragraph{Aggregation methods.} 
Seven papers (28\%) have some form of output aggregation as a quality mechanism, though with two distinct motivations. The first is \textit{complementary aggregation}: multiple strategies or sources each contribute a partial result, which are merged for coverage. Docs2KG~\cite{paper_4}, for instance, applies three parallel extraction strategies (metadata-based, structure-based, and LLM-based) and merges their results; the IDTM pipeline~\cite{paper_9} builds two knowledge graphs from different source types (theoretical documents and maintenance tickets) and fuses them. In these cases aggregation serves completeness, but not necessarily quality assurance. 

The second is \textit{redundant aggregation}: the same task is assigned to multiple workers independently, and outputs are merged or judged between various validators. FolkScope~\cite{paper_23} collects three to five crowd votes per assertion for plausibility and typicality; ~\cite{paper_8} assigns each knowledge candidate to two independent annotators to resolve disagreements. In our annotation set, redundant aggregation is limited to human annotation tasks; none of the LLM-only pipelines apply it to its generation steps (which was also a conclusion in Section~\ref{sec:coordination}).

\paragraph{Quality filtering.}
Four papers (16\%) include an explicit filtering step that precedes an evaluation or decision node, discarding low-quality candidates before passing results to subsequent processing steps. ExtracTable~\cite{paper_2} filters extraction candidates by confidence before human validation; FolkScope~\cite{paper_23} applies NLP-based plausibility filtering prior to crowd scoring. In both cases the filter is distinct from iterative improvement: rejected candidates are removed rather than returned for correction.\\

\noindent \textbf{Finding:} In our corpus, quality assurance is mostly posthoc: iterative refinement is the dominant mechanism ($n=11$). Moreover, humans mostly review or approve LLM-generated outputs rather than providing independent judgment. As Little et al.~\cite{little2010exploring} indicate, this can lead to generated ideas being anchored in first ideas. A risk in using LLMs to generate these first ideas is moreover that they are prone to producing incorrect yet confident-sounding output. Parallel generation and aggregation by both LLMs and humans (similar to the AI-follow assistance pattern by Gomez et al.~\cite{gomez2025human}) could address this issue, and is therefore an interesting avenue to consider for future research.

% \subsubsection{What remains underexplored}
% Parallel exploration, where multiple candidate outputs are generated and selected, are not observed in our corpus, whereas it may be useful in cases where the generation space is large and the optimal output is hard to specify in advance. In KE specifically: generating multiple candidate ontology structures or sets of competency questions and having a domain expert select or merge the best elements is likely to yield better coverage than a single generation. As LLMs exhibit output variability, and exploiting that quality could be a strategy to increase coverage or quality. Redundant aggregation, where the same task is processed independently by multiple agents \milan{ with different learned model distributions} for agreement checking, appears only in human annotation contexts in our corpus, and has not been applied to LLM generation steps. However, human-AI redundancy (for instance LLMs generating in parallel, humans performing majority votes) would be useful for catching systemic errors, for instance due to LLM bias. \textit{Gold-standard injection}, where known answers are seeded into worker tasks to detect low-quality output (for instance workers that are fatigued and not paying attention), may be just as valuable in LLM-based pipelines as in human crowd settings: unlike crowd workers, LLMs produce confident-sounding output regardless of correctness, making failures harder to detect without such quality checks.

\subsection{Incentivation and Ethics}
\subsubsection{Incentivation} Where incentivation is mentioned in the corpus, it follows patterns we see in crowdsourcing: monetary payment appears in the three papers that employ crowd workers for annotation tasks~\cite{paper_16,paper_23,paper_8}. Domain experts, by contrast, are recruited through academic networks~\cite{paper_30} and participate without payment. 14 of 25 papers involve experts without any discussion of how their participation is incentivised~\cite{paper_2, paper_3, paper_5, paper_6, paper_9, paper_10, paper_11, paper_12, paper_15, paper_20, paper_21, paper_25, paper_27}. The assumption, that is implicit in these works, is that experts participate out of professional interest, project obligation, or academic reciprocity. 

With increasing use of LLMs and LLM agents in various steps, new mechanisms are required. Current hybrid workflows still seem human-controlled: the human initiates or drafts each stage, and the LLM executes it. However, future workflows might shift more autonomy to LLM agents, orchestrating pipelines and selectively recruiting human contributors at specific points for approval. In these settings, conditions that motivate expert contribution~\cite{katmada2016incentive} such as alignment with the expert's domain identity, intellectual curiosity, altruism, and reputation, can become design requirements of the workflow itself. 

With the increased use of LLMs in KE workflows comes an additional incentivation challenge that is specific to human--AI collaboration: whether domain experts are willing to engage with AI-generated outputs at all. Baroni et al.~\cite{baroni2022ai} show that user acceptance of human-in-the-loop applications is shaped not only by task design but also by perceived trust in AI, perceived usefulness in collaboration, and the degree to which the human feels their contribution matters.  This means that an expert that does not trust an LLM might disengage or will have a hard time accepting LLM generated content. Those who put too much trust in LLMs will perhaps accept contents overly quickly. Therefore, hybrid KE workflows need to design for collaborative intent as well, not just task completion.

% \begin{enumerate}
% \item few mentions of incentivation, except for monetary payment in the 3 crowd worker papers. 
% \item will LLMs replace crowdworkers? no payment/gamification needed (incentivation, not having to deal with distraction etc. of humans) 
% \item Say something about this with respect to human-AI collaboration: new types of incentivation necessary to work with AI~\cite{baroni2022ai}. Baroni, Ilaria, et al. "AI-TAM: a model to investigate user acceptance and collaborative intention in human-in-the-loop AI applications." Human Computation 9.1 (2022): 1-21.
% \item in furture we will see more complex workflows similar to those we seen in crowdsourcing where the humans won't be controlling the workflow but rather joining at various stages of the process (controlled by LLM agents - maybe on WIKIDATA) and then incentives will play a role  
% \item we see from Figure~\ref{fig:subtask-tasktype}) that experts are doing macrotasks, we need better incentivation for them (link to nichesourcing). 
% \end{enumerate}

\section{Discussion}\label{sec:discussion}

\subsection{Towards More Modular Workflows}\label{sec:disc1}
\paragraph{Current trends.} 
An important theme across the three design dimensions of \textbf{decomposition}, \textbf{coordination}, and \textbf{quality assurance} is \textit{task granularity}, which has important implications for where and how humans can meaningfully contribute to hybrid workflows. The corpus, analysed in Section~\ref{sec:analysis}, indicates that LLM-based generation and evaluation tasks are largely organised as macrotasks that mirror conventional KE steps. Although these tasks may involve substantial internal reasoning or multiple operations, the workflow itself generally treats them as indivisible units. While defining macrotasks may be less laborious and while this allows the intelligent component (human or AI agent) greater flexibility in determining how to execute the task, this approach can introduce opacity into the workflow structure and hinder repeatability when agents differ in their reasoning processes and cognitive capabilities. 

This coarse granularity also shapes coordination and quality assurance patterns in the corpus. Coordination tends to follow sequential patterns because the complexity of macrotasks makes parallel distribution of subtasks difficult. We thus see iterative redundancy as the main quality assurance mechanism across the corpus, where LLMs act as the main content generators, and humans act as the main reviewers and approvers of LLM outputs rather than contributing their own judgements.  

\paragraph{Gaps and opportunities.}

Prior crowdsourcing research (e.g.,~\cite{kittur2011crowdforge,bernstein2010soylent}) has extensively explored the decomposition of work into controlled, distributed \emph{microtasks}, improving the scalability of computation by enabling a wider and more diverse pool of agents with varying skill levels to participate: tasks that are well-scoped and independent can in principle be distributed to non-expert crowd workers, as demonstrated for instance in~\cite{paper_23}. Similar principles have yet to be fully explored in hybrid KE workflows. It may also benefit AI agents, as demonstrated by chain-of-thought approaches \cite{3600270.3602070,3666122.3666639}, where breaking complex problems into intermediate reasoning steps can improve task performance and provide greater transparency into the computational process. The distribution of such tasks across heterogeneous populations of humans and AI agents with diverse capabilities remains largely unexplored, presenting an opportunity to design more scalable and adaptive hybrid KE workflows. However, KE tasks such as ontology design and schema modeling involve complex dependencies. Decomposing such tasks is therefore non-trivial, and further research is required to understand how KE tasks can be effectively decomposed into finer-grained units and if and how they can be meaningfully delegated to workers without domain expertise. Perhaps rather than fully decomposing tasks, workflows could incorporate intermediate validation criteria within macrotasks: explicit checkpoints with bounded, structured and partial outputs, to evaluate as the task progresses, which would allow errors to be identified and corrected before they propagate to the final artifact. 

Fine-grained decomposition could help with quality control and exploration of parallel solutions. 
Parallel redundancy, which is a key mechanism for quality assurance in crowdsourcing that assigns the same task independently to multiple contributors, allows outputs to be compared, validated and aggregated. However, such redundancy is difficult to implement effectively when the unit of work is a complex artifact, such as an entire ontology or a comprehensive set of competency questions. Finer-grained decomposition would additionally enable more exploration, which would allow human and LLM agents to independently generate alternative solutions that can be compared and consolidated, similar to the AI-follow assistance pattern described by Gomez et al~\cite{gomez2025human}. This may be particularly valuable, as independent contributions can reduce the risk that subsequent work becomes anchored to a single initial proposal produced by a human or LLM, similar to the finding by~\cite{little2010exploring}. When work becomes anchored in first ideas by LLMs, the final result may be susceptible to automation bias~\cite{parasuraman2000model}.
Moreover, with coarse decomposition, humans engage with already completed artefacts, such as a populated knowledge graph or a set of ontology classes, restricting their feedback to the final output rather than to intermediate steps. This limits opportunities to detect and correct errors early, before they propagate into subsequent stages of the workflow. 

A second research direction concerns the coordination of these increasingly heterogeneous workflows. Researching how LLMs could take on the role of coordinating hybrid KE workflows could enable more complex, collaborative, and dynamic workflows, where humans would no longer need to pre-specify all operational logic at design time. This could allow human experts to focus their involvement on tasks requiring genuinely creative input and domain expertise, even at the level of reformulating goals and constraints at runtime when needed, rather than operational coordination activities. Traditional static crowdsourcing workflows have been found to limit the extent and complexity of work that can be distributed~\cite{retelny2017no}. More agile and adaptable hybrid KE workflows could instead enable LLMs to dynamically adapt workflow structure, task allocation, and coordination strategies to the goals, constraints, and characteristics of each task.

Finally, beyond design questions about granularity and coordination, hybrid KE workflows could benefit from more explicit task specifications. Rather than defining tasks primarily according to stages of the technical pipeline, hybrid KE workflows could benefit from defining tasks as explicit units of work with clear inputs, outputs, and scope, tailored to the capabilities of the human or machine workers performing them.
For instance, a pipeline may say \textit{extraction} $\rightarrow$ \textit{validation}, whereas an agent and task-oriented decomposition would describe (1) what an agent receives, (2) what an agent must produce,  and in which format, and (3) the boundary of the task. This would improve comparability between workflows across papers, and would make allocation and coordination decisions more explicit. However, whether such design leads to higher-quality semantic artifacts remains to be empirically measured.

\subsection{Designing for Collaborative Human--AI Workflows}\label{sec:disc2}

\paragraph{Current trends.} 
The recurring theme across the design dimensions of \textbf{allocation}, \textbf{interaction}, \textbf{control}, and \textit{incentivation} is the lack of genuine collaborative configurations in hybrid KE workflows. Across these dimensions, the corpus shows humans as operators of workflows (as designers of the workflow and its subtasks), as well as reviewers and approvers of LLM-generated outputs rather than as co-constructors or equal collaborators in the design of knowledge artifacts. This raises the question of whether current workflow designs make full use of the complementary capabilities of human and machine agents. Incentivation mechanisms are not explicitly discussed in our corpus. While some studies recruit participants through paid crowdsourcing platforms, compensation is not described. Domain experts are similarly mentioned without explicit incentivisation mechanisms; we assume their participation is motivated by the benefits of the resulting artefacts and their intrinsic interest in the domain.

The allocation of cognitive labour across hybrid KE workflows shows complementarity: LLMs are predominantly used for generative activities and processing large-scale data, whereas humans are predominantly used for evaluation, gathering of information, and decision-making. This distribution appears to map to cognitive requirements for these activities: tasks requiring evaluative judgment and grounding in domain knowledge tend to remain led by humans, while language generation is often assigned to LLMs. The finding is also supported by the interaction patterns reported in Section~\ref{sec:analysis}, and overlaps with findings on quality assurance also discussed in~\ref{sec:disc1}, which show that humans generally enter the workflow at specific stages to review, validate, or approve machine-generated outputs, rather than participating as equal partners. Humans either specify the task at design time through prompts and workflow configuration or dynamically at runtime through interactive input. Where delegation occurs, it is triggered solely by quality thresholds in refinement or validation tasks rather than by cognitive demands of the task. LLM agency therefore remains limited and task-specific, performing activities defined in prompts such as ontology development, knowledge extraction, validation, and knowledge graph construction.

\paragraph{Gaps and opportunities.}
A key open challenge in designing hybrid KE workflows is the development of principled allocation strategies that match tasks or subtasks in the workflow to workers according to their cognitive demands, and the respective strengths and limitations of available workers, as well as their complementary skills and knowledge~\cite{hemmer2025complementarity,vaccaro2024combinations}. Humans face constraints such as cognitive fatigue and limited capacity for repetitive high-volume tasks, which may result in declining performance over time (i.e., vigilance decrement~\cite{warm2008vigilance}). Moreover, when humans are mostly employed in validation tasks, automation bias can happen, where humans become over-reliant on AI generated suggestions~\cite{klingbeil2024trust,parasuraman2000model}. LLMs, in contrast, can produce inconsistent or inaccurate outputs and lack the tacit knowledge and contextual judgment of domain experts~\cite{allen_et_al:TGDK.1.1.3,SHIMIZU2025100862}. In designing workflows, one possible design strategy is therefore to have humans propose candidate structures that LLMs subsequently compare or refine, preserving substantive human involvement while exploiting complementary machine capabilities~\cite{akata2020research,hemmer2025complementarity}. Alternatively, human and LLM generated outputs can be compared and combined, similarly to the AI-follow assistance pattern~\cite{gomez2025human}. Moreover, more integrated configurations could enable both human and LLM workers to contribute rather than restricting them to complementary functions. Such allocation decisions should not only take into account complementary expertise, but also long-term effects on humans and society. Increasing reliance on AI could gradually erode the expertise, critical judgment, and domain-specific skills of human experts that might be needed in future~\cite{macnamara2024does}.

Decisions about allocation and autonomy must also account for the particular characteristics of the knowledge artifacts being constructed. KGs and ontologies often encode subjective human conceptualisations, assumptions, and interpretations of the real world~\cite{guarino2020philosophical,hitzler2018modular}, their generation or curation by AI systems raises important ethical challenges. Fully or predominantly AI-generated knowledge representations may reproduce or amplify biases, embed contested or culturally specific perspectives~\cite{bender2021dangers,dai2024bias}, and introduce inaccuracies that can subsequently be treated as authoritative knowledge. Without appropriate human oversight, provenance, transparency, and accountability~\cite{zhang2025towards,cheruvu2026human}, such representations could potentially lead to harmful or discriminatory impacts on individuals and wider society. At the same time, AI agents may offer opportunities to support the systematic application of established modeling requirements and practices, potentially improving the consistency of knowledge artifacts~\cite{lippolis2025ontology,saeedizade2026framework}. The appropriate division of labour therefore cannot be determined solely by efficiency or immediate task performance, but must also consider the characteristics and consequences of the knowledge being produced.

These considerations are further complicated by uncertainty about semantic capabilities of LLMs. It remains unclear to what extent LLMs can genuinely capture and reason over semantic and real-world context, and whether they can be trusted with greater autonomy in knowledge engineering workflows. Apparent semantic competence may instead arise from statistical shortcuts or correlations in linguistic form learned from training data rather than grounded understanding of the underlying domain and its conceptual structure~\cite{Bender2020ClimbingData,bender2021dangers}. Such capabilities may not reliably generalise to genuinely novel or unforeseen situations. Determining which tasks can be entrusted to LLMs, under what conditions, and with what degree of human oversight therefore remains an important question for the design of hybrid KE workflows.

The lack of truly collaborative designs is a second key open challenge, as KE is inherently a process of collaborative knowledge construction~\cite{simperl2014collaborative,siorpaes2010human}. Static workflow structures can constrain workers' ability to adapt to complex and evolving tasks~\cite{retelny2017no}. Hybrid KE workflows could therefore expand existing delegation mechanisms beyond quality-based branching towards dynamic task reallocation based on cognitive requirements and worker capabilities during runtime. Allowing such allocation decisions to emerge from interactions among workers could support more adaptive forms of collaboration. 
Moreover, developing workflows that facilitate structured collaborative dialogue~\cite{akata2020research,simperl2014collaborative,gomez2025human} and examining their effects on knowledge quality, expert engagement, and the distribution of cognitive effort therefore represents a promising direction of future research. 

Lastly, there are several crowdsourcing incentivisation strategies that are yet to be explored in the hybrid KE workflow context. Crowdsourcing research has explored a broad range of intrinsic and extrinsic incentive mechanisms~\cite{katmada2016incentive,rogstadius2011assessment,mason2009financial}, several of which remain largely underexpored in hybrid KE workflows. Incentive mechanisms such as those employed by reCAPTCHA \cite{von2008recaptcha}, where humans perform tasks that machines cannot reliably complete (e.g., challenging image annotations) as a by-product of completing another activity, have not been observed in our corpus. Similarly, we have not observed gamification strategies that leverage enjoyment of the task to incentivise human contributions, despite their widespread use in crowdsourcing \cite{morschheuser2016gamification}. Other incentives, such as altruism and reputation, have contributed to the success of large-scale collaborative projects such as Wikipedia~\cite{xu2015empirical} but are also largely absent from the workflows in our corpus. Such motivations could, however, emerge as AI-supported pipelines become integrated into large collaborative semantic projects such as Wikidata\footnote{\url{https://www.wikidata.org/wiki/Wikidata:Main_Page}}. Overall, it is not yet clear what incentivisation strategies can support effective and sustainable hybrid KE workflows.
Understanding which incentive mechanisms can support effective and sustainable human participation in hybrid KE workflows therefore represents an important direction for future research. This is particularly relevant for the long-term maintenance of semantic artifacts and the sustainability of workflows, which require continued human contributions beyond their initial construction. Appropriate incentives may help sustain participation after project-specific objectives or deadlines have been reached, reducing the risk that hybrid KE workflows become one-off solutions rather than enduring mechanisms for the continuous curation and evolution of semantic resources.

\subsection{Limitations}
This study has several limitations that should be considered when interpreting the findings. First, the corpus is limited to 25 papers. Consequently, the results should not be regarded as a comprehensive representation of the knowledge engineering field, but rather as an indication of current practices observed within the selected literature.

Another consideration relates to annotations. The coding scheme was developed and refined iteratively after each validation batch (see Section~\ref{sec:ann}), which means that the coding scheme evolved per batch. Therefore, inter-annotator agreement was not quantified. To ensure consistency, annotations were validated in pairs of authors, and a final alignment review was conducted by a single author across the entire corpus (using the validation dashboard, see Figure~\ref{fig:validation-dashboard} in the Appendix) to ensure all annotations remained consistent with the final version of the coding scheme. 

Another thing to consider is that the analysed workflows were extracted from natural language descriptions rather than a direct examination of the implemented systems. The level of detail provided varies substantially across papers. As a result, the annotations reflect what authors chose to document and may not capture the full complexity of the implementations. Consequently, findings concerning task granularity and structural patterns should be understood as reflecting both how workflows are currently designed as well as reported in the knowledge engineering community. 

Finally, the analysis systematically examines current KE workflow designs against human--AI collaboration and crowdsourcing and human computation literature to identify recurring patterns, gaps, and opportunities for future work. However, it does not establish whether particular design choices lead to higher-quality semantic artifacts, which remains an open question. 

\section{Conclusions}

Knowledge engineering increasingly relies on hybrid workflows in which LLMs and humans collaborate on the construction of semantic artifacts: humans provide domain knowledge, and LLMs bring scale and the capacity to ease the translation of natural language expertise into formal representations. Introducing humans into LLM-based workflows or vise versa, however, creates design considerations that extend beyond the capabilities of either worker in isolation, and that are currently not sufficiently understood. This paper investigates these design considerations by looking at adjacent research on crowdsourcing and human computation, and human--AI interaction. Drawing on perspectives from both fields, we identified key dimensions for analysing hybrid KE workflows, and developed a coding scheme for describing hybrid KE workflows, that was subsequently applied to a corpus of 25 papers to characterise current practice. This paper makes the following four contributions: (1) a set of design dimensions for hybrid KE workflows, operationalised as an annotation codebook; (2) a corpus of 25 annotated workflows represented as graph-based artifacts using the FAIRWorkflows annotator; (3) an empirical characterisation of current workflow design; and (4) a synthesis of open challenges and opportunities for future research. 

Our findings indicate that current workflows make limited systematic use of design principles established in these adjacent fields. Task granularity represents a particularly important constraint: the prevalence of macrotasks restricts flexibility in coordination and quality assurance, as well as opportunities for meaningful human intervention and exploration of ideas through parallelisation. Moreover, across allocation, interaction, and control, humans are predominantly positioned as reviewers and approvers of LLM-generated outputs rather than as active co-constructors of knowledge artifacts, and truly collaborative workflows remain absent. This raises a broader question of whether existing hybrid workflows effectively combine the complementary capabilities of humans and LLMs, or whether they perpetuate the limitations of both. 

As LLMs become increasingly capable and integrated into KE, the design of hybrid workflows will have growing implications not only for the efficiency of knowledge production, but also for the quality, accountability, and long-term sustainability of resulting semantic artifacts. We therefore argue that hybrid workflow design should be treated as a first-class design problem in KE, with greater attention to established insights from other fields such as crowdsourcing and human--AI interaction research, that explicitly research how work can be efficiently coordinated between heterogeneous workers. 

\paragraph*{Declaration of generative AI and AI-assisted technologies in the manuscript preparation process.}
During the preparation of this work the author(s) used Claude Code (Claude Sonnet 4.6, Anthropic~\cite{anthropic2026claude}) to assist with drafting and editing sections of the manuscript based solely on content provided by the authors, as well as to check the final manuscript for errors and inconsistencies. After using this tool/service, the author(s) reviewed and edited the content as needed and take(s) full responsibility for the content of the published article.

\paragraph{Data availability.}
The annotated dataset, codebook, workflow representations, and analysis code supporting this study are publicly available on GitHub at \url{https://github.com/lisestork/HIW4KE}.

\section{Acknowledgements}
This research was (partially) supported by
the Hybrid Intelligence Center, a 10-year programme funded by the
Dutch Ministry of Education, Culture and Science through the
Netherlands Organisation for Scientific Research, Hybrid Intelligence
Centre, grant number 024.004.022, and by the Economic and Social Research Council (ESRC) under grant number UKRI1083. This publication is based upon work from COST Action CA23147 GOBLIN - Global Network on Large-Scale, Cross-domain and Multilingual Open Knowledge Graphs, supported by COST (European Cooperation in Science and Technology, https://www.cost.eu).
We also acknowledge the generous support of alumni
and friends in establishing the University of Aberdeen’s Interdisciplinary Institute, which partly enabled this research, including Dr Jane Hellman Caseley
(MBChB 1956), Professor Patrick Meares (DSc 1959), Nancy Miller (MA 1942),
Norman Robertson, Dr Ian Slessor (MBChB 1956) and Anne Young (MA 1957).
For the purpose of open access, the author has applied a Creative Commons Attribution (CC BY) licence to any Author Accepted Manuscript version arising
from this submission.

% Numbered list
% Use the style of numbering in square brackets.
% If nothing is used, default style will be taken.
%\begin{enumerate}[a)]
%\item 
%\item 
%\item 
%\end{enumerate}  

% Unnumbered list
%\begin{itemize}
%\item 
%\item 
%\item 
%\end{itemize}  

% Description list
%\begin{description}
%\item[]
%\item[] 
%\item[] 
%\end{description}  

% \clearpage %%Remove this from your manuscript

% % Figure
% \begin{figure}%[]
%   \centering
% %    \includegraphics{}
%     \caption{}\label{fig1}
% \end{figure}

% \begin{table}%[]
% \caption{}\label{tbl1}
% \begin{tabular*}{\tblwidth}{@{}LL@{}}
% \toprule
%   &  \\ % Table header row
% \midrule
%  & \\
%  & \\
%  & \\
%  & \\
% \bottomrule
% \end{tabular*}
% \end{table}

% Uncomment and use as the case may be
%\begin{theorem} 
%\end{theorem}

% Uncomment and use as the case may be
%
%\end{lemma}

%% The Appendices part is started with the command \appendix;
%% appendix sections are then done as normal sections
%% \appendix

% To print the credit authorship contribution details
%\printcredits

%% Loading bibliography style file
\bibliographystyle{model1-num-names}
%\bibliographystyle{cas-model2-names}

% Loading bibliography database
\bibliography{cas-refs}

@article{SHIMIZU2025100862,
title = {Accelerating knowledge graph and ontology engineering with large language models},
journal = {Journal of Web Semantics},
volume = {85},
pages = {100862},
year = {2025},
issn = {1570-8268},
doi = {https://doi.org/10.1016/j.websem.2025.100862},
url = {https://www.sciencedirect.com/science/article/pii/S1570826825000022},
author = {Cogan Shimizu and Pascal Hitzler},
}

@inproceedings{guarino2020philosophical,
  author    = {Guarino, Nicola and Guizzardi, Giancarlo and Mylopoulos, John},
  title     = {On the Philosophical Foundations of Conceptual Models},
  booktitle = {Information Modelling and Knowledge Bases XXXI},
  pages     = {1--15},
  volume    = {321},
  year      = {2020},
  publisher = {IOS Press},
  doi       = {10.3233/FAIA200002}
}

@inproceedings{voet2025knowledge,
  author    = {Voet, Stijn and Fleiner, Christian and Vandevelde, Simon},
  title     = {Towards Knowledge Formalization for Domain Experts using {LLMs}},
  booktitle = {Frontiers in Artificial Intelligence and Applications},
  volume    = {408},
  pages     = {496--498},
  year      = {2025},
  publisher = {IOS Press},
  doi       = {10.3233/FAIA250673}
}

@article{aggarwal2026large,
  author  = {Aggarwal, Tanay and Salatino, Angelo A. and Osborne, Francesco
             and Motta, Enrico},
  title   = {Large Language Models for Scholarly Ontology Generation:
             An Extensive Analysis in the Engineering Field},
  journal = {Information Processing and Management},
  volume  = {63},
  number  = {1},
  pages   = {104262},
  year    = {2026},
  doi     = {10.1016/j.ipm.2025.104262}
}

@inproceedings{mortensen2013ontology,
  title={Ontology quality assurance with the crowd},
  author={Mortensen, Jonathan and Musen, Mark and Noy, Natalya},
  booktitle={Proceedings of the AAAI Conference on Human Computation and Crowdsourcing},
  volume={1},
  pages={54--55},
  year={2013}, 
  doi = {10.1609/hcomp.v1i1.13111}
}

@inproceedings{giglou2024llms4ol,
  author    = {Giglou, Hamed Babaei and D'Souza, Jennifer and Auer, S{\"o}ren},
  title     = {{LLMs4OL} 2024 Overview: The 1st Large Language Models for Ontology Learning Challenge},
  booktitle = {Open Conference Proceedings},
  volume    = {4},
  pages     = {3--16},
  year      = {2024},
  publisher = {TIB Open Publishing},
  doi       = {10.52825/ocp.v4i.2473}
}

@inproceedings{amini2024complex,
  author    = {Amini, Reihaneh and Norouzi, Sanaz Saki and
               Hitzler, Pascal and Amini, Reza},
  title     = {Towards Complex Ontology Alignment Using Large Language Models},
  booktitle = {Knowledge Graphs and Semantic Web},
  series    = {Lecture Notes in Computer Science},
  volume    = {15459},
  pages     = {17--31},
  publisher = {Springer},
  year      = {2024},
  doi       = {10.1007/978-3-031-81221-7_2}
}

@inproceedings{freund2025enriching,
  author    = {Freund, Michael and Dorsch, Rene and Schmid, Sebastian and Wehr, Thomas and Harth, Andreas},
  title     = {Enriching {RDF} Data with {LLM} Based Named Entity Recognition and Linking on Embedded Natural Language Annotations},
  booktitle = {Knowledge Graphs and Semantic Web},
  series    = {Lecture Notes in Computer Science},
  volume    = {15459},
  pages     = {109--122},
  publisher = {Springer},
  year      = {2025},
  doi       = {10.1007/978-3-031-81221-7_8}
}

@inproceedings{tsaneva2024llm,
  author    = {Tsaneva, Stefani and Vasic, Stefan and Sabou, Marta},
  title     = {{LLM}-driven Ontology Evaluation: Verifying Ontology Restrictions with {ChatGPT}},
  booktitle = {Data Quality Meets Machine Learning and Knowledge Graphs},
  year      = {2024},
  note      = {Workshop co-located with the European Semantic Web Conference (ESWC 2024)},
  pages     = {15},
  url = {https://ceur-ws.org/Vol-3747/dqmlkg_paper3.pdf}
}

@article{cullen1988knowledge,
  author  = {Cullen, J. and Bryman, A.},
  title   = {The Knowledge Acquisition Bottleneck: Time for Reassessment?},
  journal = {Expert Systems},
  volume  = {5},
  number  = {3},
  pages   = {216--225},
  year    = {1988},
  doi     = {10.1111/j.1468-0394.1988.tb00065.x}
}

@article{STUDER1998161,
title = {Knowledge engineering: Principles and methods},
journal = {Data \& Knowledge Engineering},
volume = {25},
number = {1},
pages = {161--197},
year = {1998},
issn = {0169-023X},
doi = {10.1016/S0169-023X(97)00056-6},
author = {Rudi Studer and V.Richard Benjamins and Dieter Fensel},
}

@book{rule-bases,
  author    = {Hopgood, Adrian A.},
  title     = {Rule-Based Systems},
  booktitle = {Intelligent Systems for Engineers and Scientists: A Practical Guide to Artificial Intelligence},
  edition   = {4},
  pages     = {29},
  chapter   = {2},
  publisher = {CRC Press},
  year      = {2021},
  doi       = {10.1201/9781003226277-2}
}

@article{akata2020research,
  title={A research agenda for hybrid intelligence: augmenting human intellect with collaborative, adaptive, responsible, and explainable artificial intelligence},
  author={Akata, Zeynep and Balliet, Dan and De Rijke, Maarten and Dignum, Frank and Dignum, Virginia and Eiben, Guszti and Fokkens, Antske and Grossi, Davide and Hindriks, Koen and Hoos, Holger and Hung, Hayley and Jonker, Catholijn and Monz, Christof and Neerincx, Mark and Oliehoek, Frans and Prakken, Henry and Schlobach, Stefan and van der Gaag, Linda and van Harmelen, Frank and van Hoof, Herke and van Riemsdijk, Birma and van Wynsberghe, Aimee and Verbrugge, Rineke and Verheij, Bart and Vossen, Piek and Welling, Max},
  journal={Computer},
  volume={53},
  number={8},
  pages={18--28},
  year={2020},
  publisher={IEEE}, 
  doi = {10.1109/MC.2020.2996587}
}

@article{abouali_agentic_2025,
  title = {Agentic {{AI}}: A Comprehensive Survey of Architectures, Applications, and Future Directions},
  shorttitle = {Agentic {{AI}}},
  author = {Abou Ali, Mohamad and Dornaika, Fadi and Charafeddine, Jinan},
  year = 2025,
  month = nov,
  journal = {Artificial Intelligence Review},
  volume = {59},
  number = {1},
  pages = {11},
  issn = {1573-7462},
  doi = {10.1007/s10462-025-11422-4},
  urldate = {2025-11-20},
  langid = {english}
}

@article{plaat_agentic_2025,
  title={Agentic large language models, a survey},
  author={Plaat, Aske and Van Duijn, Max and Van Stein, Niki and Preuss, Mike and Van der Putten, Peter and Batenburg, Kees Joost},
  journal={Journal of Artificial Intelligence Research},
  volume={84},
  year={2025}, 
  doi={10.1613/jair.1.18675}
}

@article{gomez2025human,
  title={Human-AI collaboration is not very collaborative yet: a taxonomy of interaction patterns in AI-assisted decision making from a systematic review},
  author={Gomez, Catalina and Cho, Sue Min and Ke, Shichang and Huang, Chien-Ming and Unberath, Mathias},
  journal={Frontiers in Computer Science},
  volume={6},
  pages={1521066},
  year={2025},
  publisher={Frontiers Media SA},
  doi = {10.3389/fcomp.2024.1521066}
}

@article{naeem_stepbystep_2023,
  title = {A {{Step-by-Step Process}} of {{Thematic Analysis}} to {{Develop}} a {{Conceptual Model}} in {{Qualitative Research}}},
  author = {Naeem, Muhammad and Ozuem, Wilson and Howell, Kerry and Ranfagni, Silvia},
  year = {2023},
  month = oct,
  journal = {International Journal of Qualitative Methods},
  volume = {22},
  pages = {16094069231205789},
  issn = {1609-4069, 1609-4069},
  doi = {10.1177/16094069231205789},
  urldate = {2025-10-08},
  langid = {english}
}

@inproceedings{chklovski2005towards,
  title={Towards Managing Knowledge Collection from Volunteer Contributors.},
  author={Chklovski, Timothy and Gil, Yolanda},
  booktitle={AAAI Spring Symposium: Knowledge Collection from Volunteer Contributors},
  pages={21--27},
  year={2005}, 
  url = {https://cdn.aaai.org/Symposia/Spring/2005/SS-05-03/SS05-03-004.pdf}
}

@inproceedings{quinn2011human,
author = {Quinn, Alexander J. and Bederson, Benjamin B.},
title = {Human computation: a survey and taxonomy of a growing field},
year = {2011},
isbn = {9781450302289},
publisher = {Association for Computing Machinery},
address = {New York, NY, USA},

doi = {10.1145/1978942.1979148},
booktitle = {Proceedings of the SIGCHI Conference on Human Factors in Computing Systems},
pages = {1403–1412},
numpages = {10},
location = {Vancouver, BC, Canada},
series = {CHI '11}
}

@article{roberts_attempting_2019,
  title = {Attempting Rigour and Replicability in Thematic Analysis of Qualitative Research Data; a Case Study of Codebook Development},
  author = {Roberts, Kate and Dowell, Anthony and Nie, Jing-Bao},
  year = {2019},
  month = dec,
  journal = {BMC Medical Research Methodology},
  volume = {19},
  number = {1},
  pages = {66},
  issn = {1471-2288},
  doi = {10.1186/s12874-019-0707-y},
  urldate = {2025-10-08},
  langid = {english}
}

@inproceedings{paper_2,
  title={ExtracTable: Human-in-the-Loop Transformation of Scientific Corpora into Structured Knowledge},
  author={John, Lena and Ghanmi, Ahmed Malek and Wittenborg, Tim and Auer, S{\"o}ren and Karras, Oliver},
  booktitle={International Conference on Theory and Practice of Digital Libraries},
  pages={470--487},
  year={2026},
  organization={Springer}, 
  doi={10.1007/978-3-032-05409-8_27}
}

@inproceedings{paper_3,
  title={Enhanced ontology extraction: Integrating GPT AI with human knowledge on the example of EU standards related to semiconductor supply chains},
  author={Dimitrakopoulos, George and Ehm, Hans and Tsaousi, Eleni},
  booktitle={2024 Winter Simulation Conference (WSC)},
  pages={1955--1965},
  year={2024},
  organization={IEEE}, 
  doi={10.1109/WSC63780.2024.10838760}
}

@inproceedings{paper_4,
  title={Docs2KG: A Human-LLM Collaborative Approach to Unified Knowledge Graph Construction from Heterogeneous Documents},
  author={Sun, Qiang and Luo, Yuanyi and Zhang, Wenxiao and Li, Sirui and Li, Jichunyang and Niu, Kai and Kong, Xiangrui and Liu, Wei},
  booktitle={Companion Proceedings of the ACM on Web Conference 2025},
  pages={801--804},
  year={2025}, 
  doi={10.1145/3701716.3715309}
}

@article{paper_5,
author = {Sameer Sadruddin and Jennifer D’Souza and Eleni Poupaki and Alex Watkins and Bora Karasulu and Sören Auer and Adrie Mackus and Erwin Kessels},
title ={schema-minerpro: Agentic AI for Ontology Grounding Over LLM-Discovered Scientific Schemas in a Human-in-the-Loop Workflow},
journal = {Semantic Web},
volume = {17},
number = {3},
year = {2026},
doi = {10.1177/22104968261431521},
}

@article{paper_6,
  title={Knowledge graph validation by integrating LLMs and human-in-the-loop},
  author={Tsaneva, Stefani and Dess{\`\i}, Danilo and Osborne, Francesco and Sabou, Marta},
  journal={Information Processing \& Management},
  volume={62},
  number={5},
  pages={104145},
  year={2025},
  publisher={Elsevier}, 
  doi={10.1016/j.ipm.2025.104145}
}

@inproceedings{paper_8,
  title={COSMO: A large-scale e-commerce common sense knowledge generation and serving system at Amazon},
  author={Yu, Changlong and Liu, Xin and Maia, Jefferson and Li, Yang and Cao, Tianyu and Gao, Yifan and Song, Yangqiu and Goutam, Rahul and Zhang, Haiyang and Yin, Bing and Li, Zheng},
  booktitle={Companion of the 2024 International Conference on Management of Data},
  pages={148--160},
  year={2024},
  doi={10.1145/3626246.3653398}
}

@article{paper_9,
  title={Leveraging large language models for Human-Machine collaborative troubleshooting of complex industrial equipment faults},
  author={Wen, Sijie and Li, Fei and Zhuang, Weibin and Pan, Xinyu and Yu, Weigang and Bao, Jinsong and Li, Xinyu},
  journal={Advanced Engineering Informatics},
  volume={65},
  pages={103235},
  year={2025},
  publisher={Elsevier}, 
  doi={10.1016/j.aei.2025.103235}
}

@article{paper_10,
  title={Stitching History into Semantics: LLM-Supported Knowledge Graph Engineering for 19th-Century Greek Bookbinding},
  author={Doumanas, Dimitrios and Ntalouka, Efthalia and Vassilakis, Costas and Wallace, Manolis and Kotis, Konstantinos},
  journal={Machine Learning and Knowledge Extraction},
  volume={7},
  number={3},
  pages={59},
  year={2025},
  publisher={MDPI}, 
  doi={10.3390/make7030059}
}

@article{paper_11,
  title={Integrating neuro-symbolic AI and knowledge graph for enhanced geochemical prediction in copper deposits},
  author={Chen, Weilin and Zhang, Jiyin and Li, Wenjia and Que, Xiang and Li, Chenhao and Ma, Xiaogang},
  journal={Applied Computing and Geosciences},
  volume={27},
  pages={100259},
  year={2025},
  publisher={Elsevier}, 
  doi={10.1016/j.acags.2025.100259}
}

@article{paper_12,
  title={Ontology-Based Approach to Supplier Risk Management Using Large Language Models},
  author={Shahid, Zuha and Beckmann, Arnold and Sylla, Abdourahim and Giannetti, Cinzia and Alpan, G{\"u}lg{\"u}n},
  journal={IFAC-PapersOnLine},
  volume={59},
  number={10},
  pages={2826--2831},
  year={2025},
  publisher={Elsevier}, 
  doi={10.1016/j.ifacol.2025.09.475}
}

@article{paper_13,
  title={Methodological exploration of ontology generation with a dedicated large language model},
  author={Cappelli, Maria Assunta and Di Marzo Serugendo, Giovanna},
  journal={Electronics},
  volume={14},
  number={14},
  pages={2863},
  year={2025},
  publisher={MDPI}, 
  doi={10.3390/electronics14142863}
}

@misc{anthropic2026claude,
  author       = {{Anthropic}},
  year         = {2026},
  title        = {Claude Sonnet 4.6},
  howpublished = {\url{https://claude.ai}},
  note         = {Accessed: December 2025 -- May 2026}
}

@article{paper_15,
  title={AI-Powered system to facilitate personalized adaptive learning in digital transformation},
  author={Yao, Yao and Gonz{\'a}lez-V{\'e}lez, Horacio},
  journal={Applied Sciences},
  volume={15},
  number={9},
  pages={4989},
  year={2025},
  publisher={MDPI},
  doi       = {10.3390/app15094989},
}

@inproceedings{paper_16,
  title={Deconstructing depression stigma: Integrating ai-driven data collection and analysis with causal knowledge graphs},
  author={Meng, Han and Zhang, Renwen and Wang, Ganyi and Yang, Yitian and Qin, Peinuan and Lee, Jungup and Lee, Yi-Chieh},
  booktitle={Proceedings of the 2025 CHI Conference on Human Factors in Computing Systems},
  pages={1--21},
  year={2025},
  doi       = {10.1145/3706598.3714255},
}

@article{paper_17,
  title={Spatial Knowledge Graph-Guided Multimodal Synthesis},
  author={Xue, Yida and Bi, Zhen and Yang, Jinnan and Lou, Jungang and Chen, Kehai and Zhang, Min and Chen, Huajun and Zhang, Ningyu},
  journal={IEEE Transactions on Audio, Speech and Language Processing},
  volume={33},
  pages={4971--4981},
  year={2025},
  publisher={IEEE},
  doi       = {10.1109/taslpro.2025.3633069},
}

@inproceedings{paper_18,
  title={Scientific Knowledge Graph Construction Needs an AI-Mediated, Scientist-in-the-Loop Workflow (A Blue Sky Paper)},
  author={Stephens, Jon and Sawant, Shruti and Gupta, Amarnath},
  booktitle={2025 IEEE International Conference on eScience (eScience)},
  pages={405--414},
  year={2025},
  organization={IEEE},
  doi       = {10.1109/escience65000.2025.00085},
}

@article{steyvers2022bayesian,
  title={Bayesian modeling of human--AI complementarity},
  author={Steyvers, Mark and Tejeda, Heliodoro and Kerrigan, Gavin and Smyth, Padhraic},
  journal={Proceedings of the National Academy of Sciences},
  volume={119},
  number={11},
  pages={e2111547119},
  year={2022},
  publisher={National Academy of Sciences},
  doi       = {10.1073/pnas.2111547119},
}

@inproceedings{paper_19,
  title={Zero-shot learning for knowledge graph construction and RAG for question answering},
  author={Yang, Yaming and Bu, Huilan and Liang, Chuheng and Wei, Bo and Liu, Kangjun and Chen, Yiliang and Yun, Chentai and Zeng, Yi and Ma, Wanyi and Xu, Maolin},
  booktitle={2025 6th International Conference on Electronic Communication and Artificial Intelligence (ICECAI)},
  pages={671--677},
  year={2025},
  organization={IEEE},
  doi       = {10.1109/icecai66283.2025.11170540},
}

@article{paper_20,
  title={Leveraging generative AI to assist biocuration of medical actions for rare disease},
  author={Niyonkuru, Enock and Caufield, J Harry and Carmody, Leigh C and Gargano, Michael A and Toro, Sabrina and Whetzel, Patricia L and Blau, Hannah and Soto Gomez, Mauricio and Casiraghi, Elena and Chimirri, Leonardo and Reese, Justin T and Valentini, Giorgio and Haendel, Melissa A and Mungall, Christopher J and Robinson, Peter N },
  journal={Bioinformatics advances},
  volume={5},
  number={1},
  pages={vbaf141},
  year={2025},
  publisher={Oxford University Press},
  doi = {10.1093/bioadv/vbaf141}
}

@InProceedings{paper_21,
author="Sadruddin, Sameer
and D'Souza, Jennifer
and Poupaki, Eleni
and Watkins, Alex
and Babaei Giglou, Hamed
and Rula, Anisa
and Karasulu, Bora
and Auer, S{\"o}ren
and Mackus, Adrie
and Kessels, Erwin",

title="LLMs4SchemaDiscovery: A Human-in-the-Loop Workflow for Scientific Schema Mining with Large Language Models",
booktitle="The Semantic Web",
year="2025",
publisher="Springer Nature Switzerland",
address="Cham",
pages="244--261",
isbn="978-3-031-94578-6", 
doi={10.1007/978-3-031-94578-6_14}
}

@book{buchanan1993readings,
  title={Readings in knowledge acquisition and learning: Automating the construction and improvement of expert systems},
  author={Buchanan, Bruce G and Wilkins, David C},
  year={1993},
  isbn={978-1-55860-163-5},
  publisher={Morgan Kaufmann Publishers Inc.}
}

@InProceedings{rector2004owl,
author="Rector, Alan
and Drummond, Nick
and Horridge, Matthew
and Rogers, Jeremy
and Knublauch, Holger
and Stevens, Robert
and Wang, Hai
and Wroe, Chris",
title="OWL Pizzas: Practical Experience of Teaching OWL-DL: Common Errors {\&} Common Patterns",
booktitle="Engineering Knowledge in the Age of the Semantic Web",
year="2004",
publisher="Springer Berlin Heidelberg",
address="Berlin, Heidelberg",
pages="63--81",
doi={10.1007/978-3-540-30202-5_5},
isbn="978-3-540-30202-5"
}

@inproceedings{lippolis2025ontology,
author = {Lippolis, Anna Sofia and Saeedizade, Mohammad Javad and Keskis{\"a}rkk{\"a}, Robin and Zuppiroli, Sara and Ceriani, Miguel and Gangemi, Aldo and Blomqvist, Eva and Nuzzolese, Andrea Giovanni},
title = {Ontology Generation Using Large Language Models},
year = {2025},
isbn = {978-3-031-94574-8},
publisher = {Springer-Verlag},
address = {Berlin, Heidelberg},
doi = {10.1007/978-3-031-94575-5_18},

booktitle = {The Semantic Web: 22nd European Semantic Web Conference, ESWC 2025, Portoroz, Slovenia, June 1–5, 2025, Proceedings, Part I},
pages = {321–341},
numpages = {21},
location = {Portoroz, Slovenia}
}

@inproceedings{paper_23,
  title={Folkscope: Intention knowledge graph construction for e-commerce commonsense discovery},
  author={Yu, Changlong and Wang, Weiqi and Liu, Xin and Bai, Jiaxin and Song, Yangqiu and Li, Zheng and Gao, Yifan and Cao, Tianyu and Yin, Bing},
  booktitle={Findings of the Association for Computational Linguistics: ACL 2023},
  pages={1173--1191},
  year={2023},
  doi       = {10.18653/v1/2023.findings-acl.76},
}

@inproceedings{hu2025designing,
  title={Designing interactions with generative AI for art and creativity: A systematic review and taxonomy},
  author={Hu, Xi and Xing, Yiwen and Cai, Xudong and Zhao, Yihang and Cook, Michael and Borgo, Rita and Neate, Timothy},
  booktitle={Proceedings of the 2025 ACM Designing Interactive Systems Conference},
  pages={1126--1155},
  year={2025},
  doi       = {10.1145/3715336.3735843},
}

@incollection{cheruvu2026human,
  title={Human-in/on-the-loop design for human controllability},
  author={Cheruvu, Ria},
  booktitle={Handbook of Human-Centered Artificial Intelligence},
  pages={1259--1304},
  year={2026},
  publisher={Springer},
  doi       = {10.1007/978-981-95-3658-0_75},
}

@article{vaccaro2024combinations,
  title={When combinations of humans and AI are useful: A systematic review and meta-analysis},
  author={Vaccaro, Michelle and Almaatouq, Abdullah and Malone, Thomas},
  journal={Nature Human Behaviour},
  volume={8},
  number={12},
  pages={2293--2303},
  year={2024},
  publisher={Nature Publishing Group UK London}, 
  doi={10.1038/s41562-024-02024-1}
}

@article{corcho2024maturity,
  title={A maturity model for catalogues of semantic artefacts},
  author={Corcho, Oscar and Ekaputra, Fajar J and Heibi, Ivan and Jonquet, Clement and Micsik, Andras and Peroni, Silvio and Storti, Emanuele},
  journal={Scientific Data},
  volume={11},
  number={1},
  pages={479},
  year={2024},
  doi={10.1038/s41597-024-03185-4},
  publisher={Nature Publishing Group UK London}
}

@article{koutsiana2025knowledge,
  title={Knowledge prompting: How knowledge engineers use generative AI},
  author={Koutsiana, Elisavet and Walker, Johanna and Nwachukwu, Michelle and Zhang, Bohui and Mero{\~n}o-Pe{\~n}uela, Albert and Simperl, Elena},
  journal={Journal of Web Semantics},
  pages={100873},
  year={2025},
  publisher={Elsevier}, 
  doi={10.1016/j.websem.2025.100873}
}

@book{schreiber2000knowledge,
  title={Knowledge engineering and management: the CommonKADS methodology},
  author={Schreiber, Guus and Akkermans, Hans and Anjewierden, Anjo and De Hoog, Robert and Shadbolt, Nigel R and Van de Velde, Walter and Wielinga, Bob J},
  year={1999},
  isbn={9780262193009},
  publisher={The MIT Press},
  doi       = {10.7551/mitpress/4073.001.0001},
}

@inproceedings{hitzler2018modular,
  title={Modular ontologies as a bridge between human conceptualization and data},
  author={Hitzler, Pascal and Shimizu, Cogan},
  booktitle={Graph-Based Representation and Reasoning: 23rd International Conference on Conceptual Structures, ICCS 2018, Edinburgh, UK, June 20-22, 2018, Proceedings 23},
  pages={3--6},
  year={2018},
  organization={Springer},
  doi       = {10.1007/978-3-319-91379-7_1},
}

@article{simperl2014collaborative,
  title={Collaborative ontology engineering: a survey},
  author={Simperl, Elena and Luczak-R{\"o}sch, Markus},
  journal={The Knowledge Engineering Review},
  volume={29},
  number={1},
  pages={101--131},
  year={2014},
  doi={10.1017/S0269888913000192},
  publisher={Cambridge University Press}
}

@inproceedings{dai2024bias,
  title={Bias and unfairness in information retrieval systems: New challenges in the llm era},
  author={Dai, Sunhao and Xu, Chen and Xu, Shicheng and Pang, Liang and Dong, Zhenhua and Xu, Jun},
  booktitle={Proceedings of the 30th ACM SIGKDD Conference on Knowledge Discovery and Data Mining},
  pages={6437--6447},
  year={2024},
  doi       = {10.1145/3637528.3671458},
}

@article{siorpaes2010human,
  title={Human intelligence in the process of semantic content creation},
  author={Siorpaes, Katharina and Simperl, Elena},
  journal={World Wide Web},
  volume={13},
  pages={33--59},
  year={2010},
  publisher={Springer},
  doi={10.1007/s11280-009-0078-0}
}

@inproceedings{mortensen2013developing,
  title={Developing crowdsourced ontology engineering tasks: An iterative process},
  author={Mortensen, Jonathan M and Musen, Mark A and Noy, Natalya F},
  journal={CrowdSem'13: Proceedings of the 1st International Conference on Crowdsourcing the Semantic Web},
  pages={1--10},
  year={2013}, 
  url={https://dl.acm.org/doi/abs/10.5555/2874376.2874385}
}

@incollection{blomqvist2016engineering,
  title={Engineering ontologies with patterns--the eXtreme design methodology},
  author={Blomqvist, Eva and Hammar, Karl and Presutti, Valentina},
  series={Studies on the Semantic Web},
  booktitle={Ontology Engineering with Ontology Design Patterns},
  pages={23--50},
  year={2016},
  publisher={IOS Press},
  doi={10.3233/978-1-61499-676-7-23}
}

@inproceedings{gruninger1995methodology,
  title={Methodology for the design and evaluation of ontologies},
  author={Gruninger, Michael},
  booktitle={Proceedings of IJCAI'95, Workshop on Basic Ontological Issues in Knowledge Sharing},
  pages={1--10},
  year={1995}
}

@INPROCEEDINGS{bezerra2013evaluating,
  author={Bezerra, Camila and Freitas, Fred and Santana, Filipe},
  booktitle={2013 IEEE/WIC/ACM International Joint Conferences on Web Intelligence (WI) and Intelligent Agent Technologies (IAT)}, 
  title={Evaluating Ontologies with Competency Questions}, 
  year={2013},
  volume={3},
  number={},
  pages={284-285},
  doi={10.1109/WI-IAT.2013.199}}

@Article{allen_et_al:TGDK.1.1.3,
  author =	{Allen, Bradley P. and Stork, Lise and Groth, Paul},
  title =	{{Knowledge Engineering Using Large Language Models}},
  journal =	{Transactions on Graph Data and Knowledge},
  pages =	{3:1--3:19},
  ISSN =	{2942-7517},
  year =	{2023},
  volume =	{1},
  number =	{1},
  publisher =	{Schloss Dagstuhl -- Leibniz-Zentrum f{\"u}r Informatik},
  address =	{Dagstuhl, Germany},
  URL =		{https://drops.dagstuhl.de/entities/document/10.4230/TGDK.1.1.3},
  URN =		{urn:nbn:de:0030-drops-194777},
  doi =		{10.4230/TGDK.1.1.3}
}

@inproceedings{wu2022ai,
  title={Ai chains: Transparent and controllable human-ai interaction by chaining large language model prompts},
  author={Wu, Tongshuang and Terry, Michael and Cai, Carrie Jun},
  booktitle={Proceedings of the 2022 CHI conference on human factors in computing systems},
  pages={1--22},
  year={2022},
  doi       = {10.1145/3491102.3517582},
}

@inproceedings{khot2023decomposed,
  title={Decomposed Prompting: A Modular Approach for Solving Complex Tasks},
  author={Khot, Tushar and Trivedi, Harsh and Finlayson, Matthew and Fu, Yao and Richardson, Kyle and Clark, Peter and Sabharwal, Ashish},
  pages={69},
  booktitle={The Eleventh International Conference on Learning Representations (ICLR)},
  year={2023},
url={https://openreview.net/forum?id=_nGgzQjzaRy}
}

@inproceedings{retelny2014expert,
  title={Expert crowdsourcing with flash teams},
  author={Retelny, Daniela and Robaszkiewicz, S{\'e}bastien and To, Alexandra and Lasecki, Walter S and Patel, Jay and Rahmati, Negar and Doshi, Tulsee and Valentine, Melissa and Bernstein, Michael S},
  booktitle={Proceedings of the 27th annual ACM symposium on User interface software and technology},
  pages={75--85},
  year={2014},
  doi       = {10.1145/2642918.2647409},
}

@inproceedings{paper_30,
  title={Large Language Models Assisting Ontology Evaluation},
  author={Lippolis, Anna Sofia and Saeedizade, Mohammad Javad and Keskis{\"a}rkk{\"a}, Robin and Gangemi, Aldo and Blomqvist, Eva and Nuzzolese, Andrea Giovanni},
  booktitle={International Semantic Web Conference},
  pages={502--520},
  year={2025},
  organization={Springer},
  doi       = {10.1007/978-3-032-09527-5_27},
}

@inproceedings{paper_28,
  title={Collaborative System Synergizing Human Expertise and Large-scale Language Models for Legal Knowledge Graph Construction.},
  author={Kondo, Ryoma and Watanabe, Tomohiro and Yoshida, Takahiro and Yamasawa, Kazuyuki and Hisano, Ryohei},
  pages={53--56},
  volume={3828},
  booktitle={Proceedings of the ISWC Posters, Demos, and Industry Track},
  year={2024},
  url={https://ceur-ws.org/Vol-3828/paper9.pdf}
}

@inproceedings{paper_27,
  title={LLM-based guided generation of ontology term definitions},
  author={Bischof, Stefan and Filtz, Erwin and Parreira, Josiane Xavier and Steyskal, Simon},
  booktitle={European Semantic Web Conference},
  pages={133--137},
  year={2024},
  organization={Springer},
  doi       = {10.1007/978-3-031-78952-6_13},
}

@inproceedings{paper_26,
  title={Neon-GPT: a large language model-powered pipeline for ontology learning},
  author={Fathallah, Nadeen and Das, Arunav and De Giorgis, Stefano and Poltronieri, Andrea and Haase, Peter and Kovriguina, Liubov},
  pages={36--50},
  booktitle={Extended Semantic Web Conference, ESWC2024. Hersonissos, Greece},
  year={2024},
  doi       = {10.1007/978-3-031-78952-6_4},
}

@inproceedings{katmada2016incentive,
  title={Incentive mechanisms for crowdsourcing platforms},
  author={Katmada, Aikaterini and Satsiou, Anna and Kompatsiaris, Ioannis},
  booktitle={International conference on internet science},
  pages={3--18},
  year={2016},
  organization={Springer},
  doi       = {10.1007/978-3-319-45982-0_1},
}

@inproceedings{kittur2013future,
  title={The future of crowd work},
  author={Kittur, Aniket and Nickerson, Jeffrey V and Bernstein, Michael and Gerber, Elizabeth and Shaw, Aaron and Zimmerman, John and Lease, Matt and Horton, John},
  booktitle={Proceedings of the 2013 conference on Computer supported cooperative work},
  pages={1301--1318},
  year={2013},
  doi       = {10.1145/2441776.2441923},
}

@article{zhang2025towards,
  title={Towards explainable automated knowledge engineering with human-in-the-loop},
  author={Zhang, Bohui and Mero{\~n}o-Pe{\~n}uela, Albert and Simperl, Elena},
  journal={Semantic Web},
  volume={16},
  number={5},
  pages={5},
  year={2025},
  publisher={SAGE Publications Sage UK: London, England}, 
  doi={10.1177/22104968251382171}
}

@InProceedings{paper_25,
author="Zhang, Bohui
and Carriero, Valentina Anita
and Schreiberhuber, Katrin
and Tsaneva, Stefani
and Gonz{\'a}lez, Luc{\'i}a S{\'a}nchez
and Kim, Jongmo
and de Berardinis, Jacopo",
title="OntoChat: A Framework for Conversational Ontology Engineering Using Language Models",
booktitle="The Semantic Web: ESWC 2024 Satellite Events",
year="2025",
publisher="Springer Nature Switzerland",
address="Cham",
pages="102--121",
doi="10.1007/978-3-031-78952-6_10",
isbn="978-3-031-78952-6"
}

@article{grunde2025designing,
  title={Designing LLM chains by adapting techniques from crowdsourcing workflows},
  author={Grunde-McLaughlin, Madeleine and Lam, Michelle S and Krishna, Ranjay and Weld, Daniel S and Heer, Jeffrey},
  journal={ACM Transactions on Computer-Human Interaction},
  volume={32},
  number={3},
  pages={1--57},
  year={2025},
  publisher={ACM New York, NY}, 
  doi={10.1145/3716134}
}

@inproceedings{mansfield2021capturing,
  title={Capturing expert knowledge for building enterprise SME knowledge graphs},
  author={Mansfield, Martin and Tamma, Valentina and Goddard, Phil and Coenen, Frans},
  booktitle={Proceedings of the 11th Knowledge Capture Conference},
  pages={129--136},
  doi = {10.1145/3460210.3493569},
  year={2021}
}

@article{hemmer2025complementarity,
  title={Complementarity in human-AI collaboration: Concept, sources, and evidence},
  author={Hemmer, Patrick and Schemmer, Max and K{\"u}hl, Niklas and V{\"o}ssing, Michael and Satzger, Gerhard},
  journal={European Journal of Information Systems},
  volume={34},
  number={6},
  pages={979--1002},
  year={2025},
  publisher={Taylor \& Francis},
  doi={10.1080/0960085X.2025.2475962}
}

@inproceedings{rogstadius2011assessment,
  title={An assessment of intrinsic and extrinsic motivation on task performance in crowdsourcing markets},
  author={Rogstadius, Jakob and Kostakos, Vassilis and Kittur, Aniket and Smus, Boris and Laredo, Jim and Vukovic, Maja},
  booktitle={Proceedings of the international AAAI conference on web and social media},
  volume={5},
  pages={321--328},
  year={2011},
  doi       = {10.1609/icwsm.v5i1.14105},
}

@inproceedings{mason2009financial,
  title={Financial incentives and the ``performance of crowds''},
  author={Mason, Winter and Watts, Duncan J},
  booktitle={Proceedings of the ACM SIGKDD workshop on human computation},
  pages={77--85},
  year={2009},
  doi       = {10.1145/1600150.1600175},
}

@article{parasuraman2000model,
  title={A model for types and levels of human interaction with automation},
  author={Parasuraman, Raja and Sheridan, Thomas B and Wickens, Christopher D},
  journal={IEEE Transactions on systems, man, and cybernetics-Part A: Systems and Humans},
  volume={30},
  number={3},
  pages={286--297},
  year={2000},
  publisher={IEEE},
  doi       = {10.1109/3468.844354},
}

@inproceedings{lofi2014design,
  title={Design patterns for hybrid algorithmic-crowdsourcing workflows},
  author={Lofi, Christoph and El Maarry, Kinda},
  booktitle={2014 IEEE 16th Conference on Business Informatics},
  volume={1},
  pages={1--8},
  year={2014},
  organization={IEEE},
  doi       = {10.1109/cbi.2014.16},
}

@article{bu2018using,
author = {Bu, Qiong and Simperl, Elena and Zerr, Sergej and Li, Yunjia},
title = {Using microtasks to crowdsource DBpedia entity classification: A study in workflow design},
year = {2018},
issue_date = {2018},
publisher = {IOS Press},
address = {NLD},
volume = {9},
number = {3},
issn = {1570-0844},
doi = {10.3233/SW-170261},
journal = {Semant. Web},
month = jan,
pages = {337–354},
numpages = {18}
}

@InProceedings{hanika2014ucomp,
author="Hanika, Florian
and Wohlgenannt, Gerhard
and Sabou, Marta",
editor="Janowicz, Krzysztof
and Schlobach, Stefan
and Lambrix, Patrick
and Hyv{\"o}nen, Eero",
title="The uComp Prot{\'e}g{\'e} Plugin: Crowdsourcing Enabled Ontology Engineering",
booktitle="Knowledge Engineering and Knowledge Management",
year="2014",
publisher="Springer International Publishing",
address="Cham",
pages="181--196",
isbn="978-3-319-13704-9", 
doi={10.1007/978-3-319-13704-9_14}
}

@misc{stork2026fairworkflows,
  author    = {Stork, L.},
  title     = {{FAIRWorkflows}},
  year      = {2026},
  version   = {0.1.0},
  publisher = {Zenodo},
  doi       = {10.5281/zenodo.19473280},
  url       = {https://doi.org/10.5281/zenodo.19473280}
}

@inproceedings{cheng2015break,
  title={Break it down: A comparison of macro-and microtasks},
  author={Cheng, Justin and Teevan, Jaime and Iqbal, Shamsi T and Bernstein, Michael S},
  booktitle={Proceedings of the 33rd Annual ACM Conference on Human Factors in Computing Systems},
  pages={4061--4064},
  year={2015}, 
  doi={10.1145/2702123.2702146}
}

@Inbook{simperl2013knowledge,
author="Simperl, Elena
and Acosta, Maribel
and Fl{\"o}ck, Fabian",
editor="Michelucci, Pietro",
title="Knowledge Engineering via Human Computation",
bookTitle="Handbook of Human Computation",
year="2013",
publisher="Springer New York",
address="New York, NY",
pages="131--151",
isbn="978-1-4614-8806-4",
doi="10.1007/978-1-4614-8806-4_13"
}

@article{acosta2018detecting,
author = {Acosta, Maribel and Zaveri, Amrapali and Simperl, Elena and Kontokostas, Dimitris and Fl{\"o}ck, Fabian and Lehmann, Jens},
editor = {Marta Sabou, Lora Aroyo, Kalina Bontcheva and Alessandro Bozzon},
title = {Detecting Linked Data quality issues via crowdsourcing: A DBpedia study},
year = {2018},
issue_date = {2018},
publisher = {IOS Press},
address = {NLD},
volume = {9},
number = {3},
issn = {1570-0844},
doi = {10.3233/SW-160239},
journal = {Semantic Web},
month = jan,
pages = {303–335},
numpages = {33}
}

@inproceedings{snow2008cheap,
  title={Cheap and fast--but is it good? evaluating non-expert annotations for natural language tasks},
  author={Snow, Rion and O’connor, Brendan and Jurafsky, Dan and Ng, Andrew Y},
  booktitle={Proceedings of the 2008 conference on empirical methods in natural language processing},
  pages={254--263},
  year={2008}, 
  url={https://aclanthology.org/D08-1027/}
}

@inproceedings{kittur2008crowdsourcing,
author = {Kittur, Aniket and Chi, Ed H. and Suh, Bongwon},
title = {Crowdsourcing user studies with Mechanical Turk},
year = {2008},
isbn = {9781605580111},
publisher = {Association for Computing Machinery},
address = {New York, NY, USA},

doi = {10.1145/1357054.1357127},
booktitle = {Proceedings of the SIGCHI Conference on Human Factors in Computing Systems},
pages = {453–456},
numpages = {4},
location = {Florence, Italy},
series = {CHI '08}
}

@inproceedings{kittur2011crowdforge,
  title={Crowdforge: Crowdsourcing complex work},
  author={Kittur, Aniket and Smus, Boris and Khamkar, Susheel and Kraut, Robert E},
  booktitle={Proceedings of the 24th annual ACM symposium on User interface software and technology},
  pages={43--52},
  year={2011}, 
  doi={10.1145/2047196.2047202}
}

@article{dawid1979maximum,
  title={Maximum likelihood estimation of observer error-rates using the EM algorithm},
  author={Dawid, Alexander Philip and Skene, Allan M},
  journal={Journal of the Royal Statistical Society: Series C (Applied Statistics)},
  volume={28},
  number={1},
  pages={20--28},
  year={1979},
  publisher={Wiley Online Library},
  doi       = {10.2307/2346806},
}

@inproceedings{little2010exploring,
  title={Exploring iterative and parallel human computation processes},
  author={Little, Greg and Chilton, Lydia B and Goldman, Max and Miller, Robert C},
  booktitle={Proceedings of the ACM SIGKDD workshop on human computation},
  pages={68--76},
  year={2010},
  doi       = {10.1145/1753846.1754145},
}

@inproceedings{bernstein2010soylent,
  title={Soylent: a word processor with a crowd inside},
  author={Bernstein, Michael S and Little, Greg and Miller, Robert C and Hartmann, Bj{\"o}rn and Ackerman, Mark S and Karger, David R and Crowell, David and Panovich, Katrina},
  booktitle={Proceedings of the 23nd annual ACM symposium on User interface software and technology},
  pages={313--322},
  year={2010}, 
  doi={10.1145/1866029.1866078}
}

@article{baroni2022ai,
  title={AI-TAM: a model to investigate user acceptance and collaborative intention in human-in-the-loop AI applications},
  author={Baroni, Ilaria and Calegari, Gloria Re and Scandolari, Damiano and Celino, Irene},
  journal={Human Computation},
  volume={9},
  number={1},
  pages={1--21},
  year={2022},
  doi       = {10.15346/hc.v9i1.134},
}

@article{feng2025levels,
  title={Levels of autonomy for ai agents},
  author={McDonald, David W and Zhang, Amy X},
  journal={arXiv preprint arXiv:2506.12469},
  year={2025}
}

@inproceedings{little2010turkit,
  title={Turkit: human computation algorithms on mechanical turk},
  author={Little, Greg and Chilton, Lydia B and Goldman, Max and Miller, Robert C},
  booktitle={Proceedings of the 23nd annual ACM symposium on User interface software and technology},
  pages={57--66},
  year={2010}, 
  doi={10.1145/1866029.1866040}
}

@InProceedings{10.1007/978-3-642-35176-1_33,
author="Sarasua, Cristina
and Simperl, Elena
and Noy, Natalya F.",
editor="Cudr{\'e}-Mauroux, Philippe
and Heflin, Jeff
and Sirin, Evren
and Tudorache, Tania
and Euzenat, J{\'e}r{\^o}me
and Hauswirth, Manfred
and Parreira, Josiane Xavier
and Hendler, Jim
and Schreiber, Guus
and Bernstein, Abraham
and Blomqvist, Eva",
title="CrowdMap: Crowdsourcing Ontology Alignment with Microtasks",
booktitle="The Semantic Web -- ISWC 2012",
year="2012",
publisher="Springer Berlin Heidelberg",
address="Berlin, Heidelberg",
pages="525--541",
isbn="978-3-642-35176-1", 
doi={10.1007/978-3-642-35176-1_33}
}

@article{modular,
  title={Modular ontology modeling},
  author={Shimizu, Cogan and Hammar, Karl and Hitzler, Pascal},
  journal={Semantic Web},
  volume={14},
  number={3},
  pages={459--489},
  year={2023},
  publisher={IOS Press}, 
  doi={10.3233/SW-222886}
}

@article{schillerH,
  title={The Human Factor in Detecting Errors of Large Language Models: A Systematic Literature Review and Future Research Directions},
  author={Schiller, Christian A},
  journal={arXiv preprint arXiv:2403.09743},
  year={2024},
  doi={10.48550/arXiv.2403.09743}
}

@article{gruber,
  author    = {Thomas Gruber},
  title     = {A Translation Approach to Portable Ontology Specifications},
  journal   = {Knowledge Acquisition},
  year      = {1993},
  volume    = {5},
  number    = {2},
  pages     = {199--220},
  publisher = {Elsevier},
  doi = {10.1006/knac.1993.1008}
}

@article{paper_1,
  title={OntoGenix: Leveraging Large Language Models for enhanced ontology engineering from datasets},
  author={Val-Calvo, Mikel and Aranguren, Mikel Ega{\~n}a and Mulero-Hern{\'a}ndez, Juan and Almagro-Hern{\'a}ndez, Gin{\'e}s and Deshmukh, Prashant and Bernab{\'e}-D{\'\i}az, Jos{\'e} Antonio and Espinoza-Arias, Paola and S{\'a}nchez-Fern{\'a}ndez, Jos{\'e} Luis and Mueller, Juergen and Fern{\'a}ndez-Breis, Jesualdo Tom{\'a}s},
  journal={Information Processing \& Management},
  volume={62},
  number={3},
  pages={104042},
  year={2025},
  publisher={Elsevier},
  doi       = {10.1016/j.ipm.2024.104042},
}

@inproceedings{madaan2023neurips-selfrefine,
  title     = {{Self-Refine: Iterative Refinement with Self-Feedback}},
  author    = {Madaan, Aman and Tandon, Niket and Gupta, Prakhar and Hallinan, Skyler and Gao, Luyu and Wiegreffe, Sarah and Alon, Uri and Dziri, Nouha and Prabhumoye, Shrimai and Yang, Yiming and Gupta, Shashank and Majumder, Bodhisattwa Prasad and Hermann, Katherine and Welleck, Sean and Yazdanbakhsh, Amir and Clark, Peter},
  booktitle = {Neural Information Processing Systems},
  year      = {2023},
  pages = {46534--46594}, 
  volume = {36}, 
  doi       = {10.52202/075280-2019},
}

@inproceedings{lantow2016ontometrics,
  author    = {Birger Lantow},
  title     = {OntoMetrics: Putting Metrics into Use for Ontology Evaluation},
  booktitle = {Proceedings of the 8th International Joint Conference on
               Knowledge Discovery, Knowledge Engineering and Knowledge Management
               (KEOD 2016)},
  year      = {2016},
  pages     = {186--191},
  publisher = {SciTePress},
  doi       = {10.5220/0006084601860191}
}

@article{zheng2023judging,
  title={Judging llm-as-a-judge with mt-bench and chatbot arena},
  author={Zheng, Lianmin and Chiang, Wei-Lin and Sheng, Ying and Zhuang, Siyuan and Wu, Zhanghao and Zhuang, Yonghao and Lin, Zi and Li, Zhuohan and Li, Dacheng and Xing, Eric P and Zhang, Hao and Gonzalez, Joseph E and Stoica, Ion},
  journal={Advances in neural information processing systems},
  volume={36},
  pages={46595--46623},
  year={2023},
  doi       = {10.52202/075280-2020},
}

@article{warm2008vigilance,
  title={Vigilance requires hard mental work and is stressful},
  author={Warm, Joel S and Parasuraman, Raja and Matthews, Gerald},
  journal={Human factors},
  volume={50},
  number={3},
  pages={433--441},
  year={2008},
  publisher={SAGE Publications Sage CA: Los Angeles, CA},
  doi = {10.1518/001872008X312152},
  url = {https://doi.org/10.1518/001872008X312152}
}

@article{klingbeil2024trust,
  title={Trust and reliance on AI—An experimental study on the extent and costs of overreliance on AI},
  author={Klingbeil, Artur and Gr{\"u}tzner, Cassandra and Schreck, Philipp},
  journal={Computers in Human Behavior},
  volume={160},
  pages={108352},
  year={2024},
  publisher={Elsevier}, 
  doi = {10.1016/j.chb.2024.108352}
}

@inproceedings{bender2021dangers,
  title={On the dangers of stochastic parrots: Can language models be too big?},
  author={Bender, Emily M and Gebru, Timnit and McMillan-Major, Angelina and Shmitchell, Shmargaret},
  booktitle={Proceedings of the 2021 ACM Conference on Fairness, Accountability, and Transparency},
  pages={610--623},
  year={2021}, 
  doi = {10.1145/3442188.3445922}
}

@article{xu2015empirical,
  title={An empirical study of the motivations for content contribution and community participation in Wikipedia},
  author={Xu, Bo and Li, Dahui},
  journal={Information \& management},
  volume={52},
  number={3},
  pages={275--286},
  year={2015},
  publisher={Elsevier},
  doi={10.1016/j.im.2014.12.003}
}

@article{saeedizade2026framework,
  title={A Framework for Assessing LLM Consistency in Knowledge Engineering},
  author={Saeedizade, Mohammad Javad and Alharbi, Reham and Babaei Giglou, Hamed and Sofia Lippolis, Anna and Blomqvist, Eva and Tamma, Valentina and Grasso, Floriana and Payne, Terry R and D’Souza, Jennifer and Auer, S{\"o}ren and Giovanni Nuzzolese, Andrea and Keskisärkkä, Robin and Valeyil, Zebah},
  journal={Semantic Web},
  volume={17},
  number={5},
  year={2026},
  publisher={SAGE Publications Sage UK: London, England},
  doi = {doi.org/10.1177/22104968261479512}
}

@article{macnamara2024does,
  title={Does using artificial intelligence assistance accelerate skill decay and hinder skill development without performers’ awareness?},
  author={Macnamara, Brooke N and Berber, Ibrahim and {\c{C}}avu{\c{s}}o{\u{g}}lu, M Cenk and Krupinski, Elizabeth A and Nallapareddy, Naren and Nelson, Noelle E and Smith, Philip J and Wilson-Delfosse, Amy L and Ray, Soumya},
  journal={Cognitive Research: Principles and Implications},
  volume={9},
  number={1},
  pages={46},
  year={2024},
  publisher={Springer},
  doi = {10.1186/s41235-024-00572-8}
}

@article{retelny2017no,
author = {Retelny, Daniela and Bernstein, Michael S. and Valentine, Melissa A.},
title = {No Workflow Can Ever Be Enough: How Crowdsourcing Workflows Constrain Complex Work},
year = {2017},
issue_date = {November 2017},
publisher = {Association for Computing Machinery},
address = {New York, NY, USA},
volume = {1},
number = {CSCW},
url = {https://doi.org/10.1145/3134724},
doi = {10.1145/3134724},
journal = {Proc. ACM Hum.-Comput. Interact.},
month = dec,
articleno = {89},
numpages = {23}
}

@article{von2008recaptcha,
  title={recaptcha: Human-based character recognition via web security measures},
  author={Von Ahn, Luis and Maurer, Benjamin and McMillen, Colin and Abraham, David and Blum, Manuel},
  journal={Science},
  volume={321},
  number={5895},
  pages={1465--1468},
  year={2008},
  publisher={American Association for the Advancement of Science},
  doi       = {10.1126/science.1160379},
}

@inproceedings{morschheuser2016gamification,
  title={Gamification in crowdsourcing: a review},
  author={Morschheuser, Benedikt and Hamari, Juho and Koivisto, Jonna},
  booktitle={2016 49th Hawaii international conference on system sciences (HICSS)},
  pages={4375--4384},
  year={2016},
  organization={IEEE},
  doi       = {10.1109/hicss.2016.543},
}

@Book{kgs-hogan,
  author    = {Hogan, Aidan and Blomqvist, Eva and Cochez, Michael and d'Amato, Claudia and de Melo, Gerard and Guti\'errez, Claudio and Kirrane, Sabrina and Labra Gayo, Jos\'e Emilio and Navigli, Roberto and Neumaier, Sebastian and Ngonga Ngomo, Axel-Cyrille and Polleres, Axel and Rashid, Sabbir M. and Rula, Anisa and Schmelzeisen, Lukas and Sequeda, Juan F. and Staab, Steffen and Zimmermann, Antoine},
  publisher = {Springer},
  title     = {{K}nowledge {G}raphs},
  year      = {2021},
  isbn      = {9783031007903},
  number    = {22},
  series    = {Synthesis Lectures on Data, Semantics, and Knowledge},
  doi       = {10.2200/S01125ED1V01Y202109DSK022},
  language  = {English},
  numpages  = {237},
  url       = {https://kgbook.org/},
}

@Article{kgs-noy,
  author     = {Noy, Natasha and Gao, Yuqing and Jain, Anshu and Narayanan, Anant and Patterson, Alan and Taylor, Jamie},
  journal    = {Commun. ACM},
  title      = {Industry-scale knowledge graphs: lessons and challenges},
  year       = {2019},
  issn       = {0001-0782},
  month      = jul,
  number     = {8},
  pages      = {36–43},
  volume     = {62},
  address    = {New York, NY, USA},
  doi        = {10.1145/3331166},
  issue_date = {August 2019},
  numpages   = {8},
  publisher  = {Association for Computing Machinery},
  url        = {https://doi.org/10.1145/3331166},
}

@Book{expert-lenat,
  editor    = {Hayes-Roth, Frederick and Waterman, Donald A. and Lenat, Douglas B.},
  publisher = {Addison-Wesley Longman Publishing Co., Inc.},
  title     = {Building expert systems},
  year      = {1983},
  address   = {Reading, Mass.},
  isbn      = {0201106868},
 
  pages     = {xvi, 444},
}

@Article{llm-kg-roadmap,
  author     = {Pan, Shirui and Luo, Linhao and Wang, Yufei and Chen, Chen and Wang, Jiapu and Wu, Xindong},
  journal    = {IEEE Trans. on Knowl. and Data Eng.},
  title      = {Unifying Large Language Models and Knowledge Graphs: A Roadmap},
  year       = {2024},
  issn       = {1041-4347},
  month      = jul,
  number     = {7},
  pages      = {3580–3599},
  volume     = {36},
  address    = {USA},
  doi        = {10.1109/TKDE.2024.3352100},
  issue_date = {July 2024},
  numpages   = {20},
  publisher  = {IEEE Educational Activities Department},
  url        = {https://doi.org/10.1109/TKDE.2024.3352100},
}

@inproceedings{3600270.3602070,
author = {Wei, Jason and Wang, Xuezhi and Schuurmans, Dale and Bosma, Maarten and Ichter, Brian and Xia, Fei and Chi, Ed H. and Le, Quoc V. and Zhou, Denny},
title = {Chain-of-thought prompting elicits reasoning in large language models},
year = {2022},
isbn = {9781713871088},
publisher = {Curran Associates Inc.},
address = {Red Hook, NY, USA},
booktitle = {Proceedings of the 36th International Conference on Neural Information Processing Systems},
articleno = {1800},
pages = {1--43},
location = {New Orleans, LA, USA},
series = {NIPS '22},
  doi       = {10.52202/068431-1800},
}

@inproceedings{3666122.3666639,
author = {Yao, Shunyu and Yu, Dian and Zhao, Jeffrey and Shafran, Izhak and Griffiths, Thomas L. and Cao, Yuan and Narasimhan, Karthik},
title = {Tree of thoughts: deliberate problem solving with large language models},
year = {2023},
publisher = {Curran Associates Inc.},
address = {Red Hook, NY, USA},
booktitle = {Proceedings of the 37th International Conference on Neural Information Processing Systems},
articleno = {517},
pages = {1--14},
location = {New Orleans, LA, USA},
series = {NIPS '23},
  doi       = {10.52202/075280-0517},
}

@article{poveda2014oops,
  title     = {{OOPS! (OntOlogy Pitfall Scanner!): An On-line Tool for Ontology Evaluation}},
  author    = {Poveda-Villal{\'o}n, Mar{\'i}a and G{\'o}mez-P{\'e}rez, Asunci{\'o}n and Su{\'a}rez-Figueroa, Mari Carmen},
  journal   = {International Journal on Semantic Web and Information Systems (IJSWIS)},
  volume    = {10},
  number    = {2},
  pages     = {7--34},
  year      = {2014},
  publisher = {IGI Global}, 
  doi = {10.4018/ijswis.2014040102}
}

@Article{neon,
  author   = {Suárez-Figueroa, Mari Carmen and Gómez-Pérez, Asunción and Fernández-López, Mariano},
  journal  = {Applied Ontology},
  title    = {The NeOn Methodology framework: A scenario-based methodology for ontology development},
  year     = {2015},
  number   = {2},
  pages    = {107-145},
  volume   = {10},
  doi      = {10.3233/AO-150145},
  eprint   = {https://journals.sagepub.com/doi/pdf/10.3233/AO-150145},
  url      = {https://journals.sagepub.com/doi/abs/10.3233/AO-150145},
}

@inproceedings{Bender2020ClimbingData,
    title = "Climbing towards {NLU}: {On} Meaning, Form, and Understanding in the Age of Data",
    author = "Bender, Emily M.  and
      Koller, Alexander",
    editor = "Jurafsky, Dan  and
      Chai, Joyce  and
      Schluter, Natalie  and
      Tetreault, Joel",
    booktitle = "Proceedings of the 58th Annual Meeting of the Association for Computational Linguistics",
    month = jul,
    year = "2020",
    publisher = "Association for Computational Linguistics",
    doi = "10.18653/v1/2020.acl-main.463",
    pages = "5185--5198"
}

\onecolumn
\appendix
\section{Annotation Validation}

\begin{center}
\begin{minipage}{0.95\textwidth}

  \includegraphics[
    width=\linewidth,
    height=.72\textheight,
    keepaspectratio
  ]{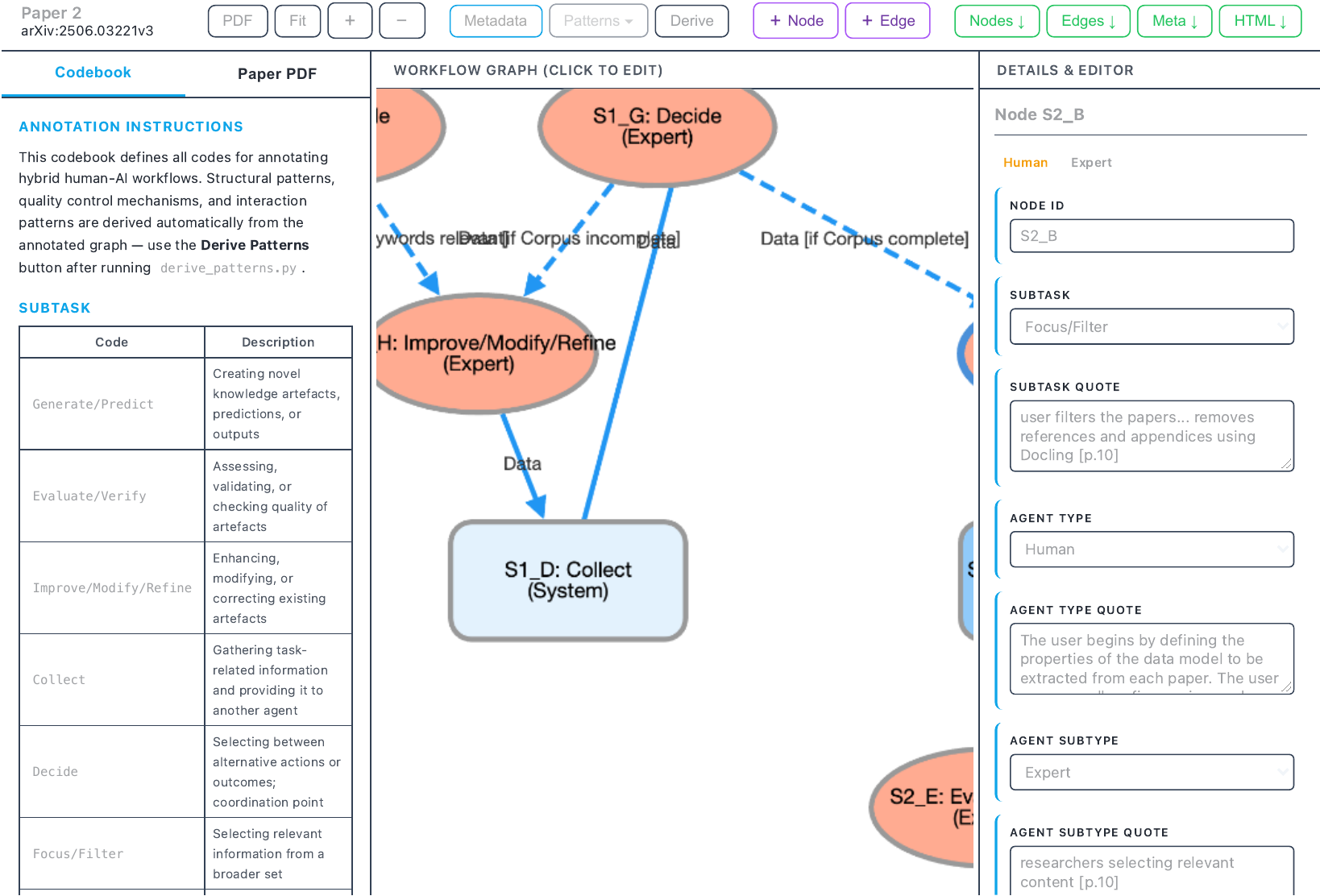}

  \medskip

  \refstepcounter{figure}
  \label{fig:FAIRWorkflows-annotator}

  \sffamily\small
  \textbf{Figure \thefigure.}
  The FAIRWorkflows annotator (currently showing the workflow of paper~\cite{paper_2}) displays the codebook (left), an editable
  workflow graph (center), and a node and edge detail editor with fields to
  capture quotes (right). The toolbar supports PDF loading, graph navigation
  and editing, and exports of data as csv files.

\end{minipage}
\end{center}

\begin{center}
\begin{minipage}{0.95\textwidth}

  \includegraphics[
    width=\linewidth,
    height=.80\textheight,
    keepaspectratio
  ]{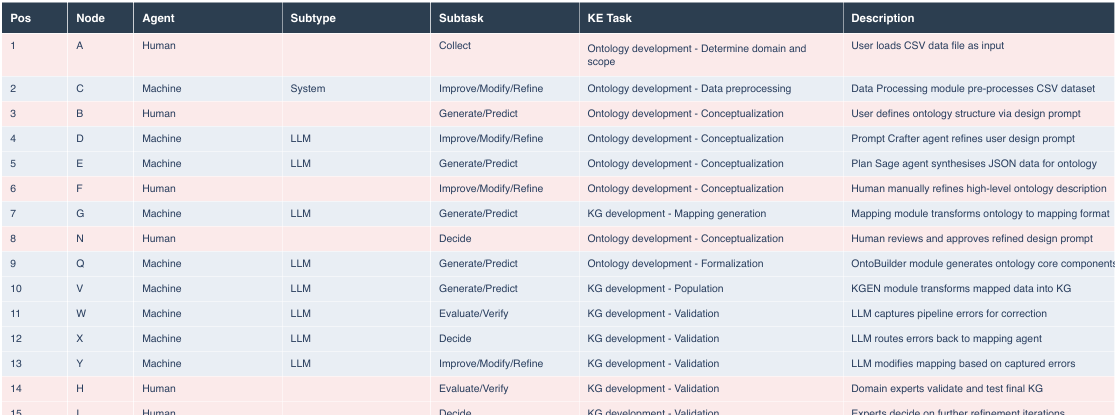}

  \medskip

  \refstepcounter{figure}
  \label{fig:validation-dashboard}

  \sffamily\small
  \textbf{Figure \thefigure.}
  Validation dashboard for paper 1~\cite{paper_1}, used to manually check
  and correct codes (e.g., correspondences between subtask descriptions,
  subtask granularity, and KE task).

\end{minipage}
\end{center}
%\bio{}
% Here goes the biography details.
%\endbio

%\bio{pic1}
% Here goes the biography details.
%\endbio

\end{document}